\documentclass[letterpaper,journal,comsoc]{IEEEtran}

\usepackage{amsmath,amssymb,amsfonts,bm}
\usepackage{graphicx}
\usepackage{cite}
\usepackage{url}
\usepackage{array}
\usepackage{float}
\usepackage{caption}
\usepackage{algorithm}
\usepackage{algorithmic}
\usepackage{color}
\usepackage[caption=false,font=normalsize,labelfont=sf,textfont=sf]{subfig}
\usepackage{diagbox}        %
\usepackage{threeparttable} %
\usepackage{booktabs}       %

\title{An Adaptive Optimization Framework for Joint Design of Doppler-Resilient Discrete Phase Complementary Sequences and Receiving Filters for Multichannel Radars}

\author{Yuke~Li,~\IEEEmembership{Member,~IEEE}, Zhonghuan~Yan,
Junbo~Wang,~\IEEEmembership{Member,~IEEE},
Xinhu~Zheng,~\IEEEmembership{Member,~IEEE} and
Yongxing~Zhou,~\IEEEmembership{Fellow,~IEEE}%
\thanks{This work has been submitted to the IEEE for possible publication. Copyright may be transferred without notice, after which this version may no longer be accessible.}%
\thanks{This work was jointly supported by the Fundamental Research Funds for the
Central Universities under Grant D5000250060 and Grant D5000250044,
and the Natural Science Basic Research Program of Shaanxi under
Grant 2025JC-YBQN-805 and Grant 2025JC-YBQN-882.}%
\thanks{Yuke Li and Zhonghuan Yan are co-first authors. Corresponding author: Yuke Li.}%
\thanks{Yuke Li, Zhonghuan Yan, and Junbo Wang are with the School of Software, Northwestern Polytechnical University, Xi'an 710072, China (e-mail: liyuke@nwpu.edu.cn; yanzhonghuan@mail.nwpu.edu.cn; \mbox{jbwang@nwpu.edu.cn}). }%
\thanks{Junbo Wang and Xinhu Zheng contributed equally to this work.}%
\thanks{Xinhu Zheng is with the Intelligent Transportation Thrust, Systems Hub, Hong Kong University of Science and Technology (Guangzhou), Guangzhou 511400, China (e-mail: xinhuzheng@hkust-gz.edu.cn).}%
\thanks{Yongxing Zhou is with the Beijing University of Posts and Telecommunications, Beijing, China (e-mail: yongxing.zhou@bupt.edu.cn). }%
}
\begin{document}

\maketitle
\begin{abstract}
Designing Doppler-resilient waveforms with good auto- and
cross-ambiguity function (AAF and CAF) properties has been a
longstanding and challenging problem in multichannel radar systems.
This paper proposes an adaptive optimization framework for the joint
design of discrete-phase complementary sequences and receive filters
in multichannel radar, with the goal of achieving a thumbtack-shaped
AAF and near-zero CAFs within a prescribed range-Doppler region of
interest (ROI). The adaptivity of the proposed framework manifests in
two aspects. First, multiple optimization objectives, namely sidelobe
suppression and signal-to-noise ratio loss (SNRL), can be adaptively
weighted to balance the trade-off between them. Second, an adaptive
peak sidelobe level (PSL) suppression algorithm is proposed, reducing
the sidelobes within the ROI to an extremely low level. The resulting
nonconvex multiobjective optimization problem (MOOP) is solved via an
alternating iterative algorithm, which combines the
majorization--minimization (MM) method for receive-filter design and a
coordinate-descent (CD) scheme for discrete-phase sequence design. To
improve computational efficiency, fast Fourier transform (FFT)
operations and a squared extrapolation (SQUAREM) strategy are
incorporated to accelerate convergence, reducing the convergence time
by $40.8\%$. Numerical simulations demonstrate that the PSL of the
proposed framework can be suppressed to $-55.94$~dB, achieving over
$20$~dB gains compared with the state-of-the-art benchmark within the
same normalized Doppler ROI $[-0.5,0.5]$, while at the cost of only little SNRL of $0.5$\,dB.
\end{abstract}

\section{INTRODUCTION}
\label{sec:introduction}

Enhanced spatial resolution and parameter estimation have driven the rapid development of multichannel radar systems, such as multiple-input multiple-output (MIMO) radars \cite{Li2020MIMO} and simultaneous polarimetric radars \cite{Huang2020Doppler}.
Designing multichannel radar waveforms is more complex than designing single-channel radar waveforms, because a set of orthogonal waveforms is transmitted through multiple transmitting channels, and the received echo signals are then processed by all receiving channels. Therefore, waveform orthogonality is very important to ensure that multiple transmitted waveforms can be effectively separated at the receiver \cite{Wu2018TxRxMM,Tan2022Joint}.
Multichannel radar waveforms should achieve low range sidelobes in auto-channel AFs and near-zero cross-channel AFs within the prescribed ROI. Furthermore, to maximize the output efficiency of nonlinear power amplifiers and prevent waveform nonlinear distortion, radar system waveforms should satisfy the unimodular constraint \cite{Wang2022MIMO,Zhang2022Orthogonal}.

For multi-channel radar systems, the waveform design methods can be broadly categorized into two classes based on the range of allowable phase values, i.e., continuous-phase design \cite{Stoica2009Mismatched} and discrete-phase design \cite{He2017DiscretePhase,Cui2021Discrete}. Continuous-phase waveforms allow the phase to assume any value in $[0, 2\pi)$, offering greater design flexibility at the cost of more stringent hardware precision requirements \cite{Stoica2009Mismatched}. In contrast, discrete-phase waveforms restrict the phase to a finite alphabet, which significantly reduces the implementation complexity and hardware cost of the waveform generator, making them more practical for engineering applications \cite{Cui2021Discrete,He2017DiscretePhase}. However, when both the discrete-phase and unimodular constraints are considered, the difficulty of solving the optimization problem is substantially increased, rendering the discrete-phase waveform design a challenging task.

According to the transmission mode of pulses, waveforms can be broadly categorized into single long-sequence waveforms and complementary sequence set (CSS) waveforms. Single long-sequence waveforms have been extensively studied and can be broadly divided into two categories. The first category comprises sequences obtained from algebraic construction theory, such as M-sequences\cite{Alves2022Doppler}, Gold sequences\cite{Yedla2015Importance}, and Zadoff-Chu sequences\cite{Gaydos2024Constant}, which provide closed-form constructions with well-characterized correlation properties \cite{Qu2023ISACSurvey}. The second category is based on computational intelligence and numerical optimization, exemplified by the cyclic algorithm new (CAN), weighted CAN (WeCAN) and the CAN-type cyclic optimization framework algorithm\cite{Stoica2009Unimodular}, which iteratively minimize the integrated sidelobe level (ISL) of unimodular sequences \cite{Stoica2009Mismatched}. These CAN-based polyphase code design\cite{Jena2021CWRadar} and besides the accelerated iterative sequential optimization (AISO) algorithm are all based on continuous-phase single long-sequence waveforms. For discrete-phase designs, coordinate-descent-based (CD) methods directly tackle the problem of waveform design under the unimodular and finite-alphabet constraints, such as the WPSL-CD algorithm~\cite{Huang2020Doppler} and majorization-minimization coordinate descent (MMCD) algorithm~\cite{Song2016MMCD}. Chen~et~al.~\cite{Chen2024DPSW} extended the MMCD framework to the joint design of discrete-phase single sequence waveforms (DPSSWs) and receive filters for multichannel radar. Among these approaches, the weighted ISL and the peak sidelobe level (PSL) of unimodular sequences are commonly adopted metrics for evaluating waveform performance\cite{Stoica2009Mismatched, Cui2017LocalAF}.

Complementary sequence sets (CSS) can leverage the ideal aperiodic autocorrelation property within each sequence and the perfect inter-set orthogonality between any two distinct sets, making them particularly attractive for multichannel systems \cite{Wang2021NullSpace}. However, even a small Doppler offset rapidly disrupts the orthogonality, producing severe range-Doppler sidelobes for moving targets. This Doppler sensitivity limits the applicability of CSS to moving-target detection in practical systems such as aerial surveillance \cite{Amar2023Designing} and autonomous vehicles \cite{Zhao2023Doppler, Yang2020Dual}. To address this issue, several Doppler-resilient CSS design methods have been proposed, which can be broadly classified into two categories, i.e., transmit-only design methods and joint transmit–receive design methods.

\textit{1) Transmit-only design:} Transmit-only methods focus solely on waveform design without incorporating mismatched receive filters.
Pezeshki~et~al.~\cite{Pezeshki2008Golay} first introduced the Prouhet-Thue-Morse (PTM) sequence to arrange the transmit order of Golay complementary pairs (GCPs). The PTM sequence creates high-order spectral nulls at zero Doppler, which suppress range sidelobes within a target Doppler band.
To further improve the Doppler resolution of GCP-based waveforms, Zhu~et~al.~\cite{Zhu2023Golay} proposed a pointwise thresholding processor (PTP) that merges the delay-Doppler outputs of the binomial design and the weighted-average Doppler method through a threshold-based summation. An earlier variant, the pointwise minimization processor (PMP)~\cite{Zhu2017PMP}, combines the same two outputs via a pointwise minimum operation to expand the sidelobe blanking region while preserving Doppler resolution.
Despite these advances, GCPs are available only for a highly restricted set of lengths, which limits waveform design flexibility.
To relax this constraint, Z-complementary pairs (ZCPs) were developed. ZCPs replace the ideal all-lag complementary condition of GCPs with a zero-correlation zone (ZCZ), making them constructible for a much wider range of sequence lengths.
Shen~et~al.~\cite{Shen2024PZCP} introduced preferred Z-complementary pairs (PZCPs), which achieve both Z-complementary auto-correlation and zero cross-correlation within the ZCZ. By pairing PZCPs with equal-sums-of-powers (ESP) sequences, they constructed Doppler-resilient pulse trains with good sidelobe suppression.
Wang~et~al.~\cite{Wang2021QOZCP} proposed quasi-orthogonal ZCPs (QOZCPs) via a successive majorization-minimization (SDAMM) method, and showed that QOZCP waveforms are more Doppler-resilient than classical Golay waveforms in fully polarimetric radar.
Further extending the transmit-only line to multi-channel systems, Li~et~al.~\cite{Li2025CCS} proposed a Pareto multiobjective optimization framework for designing unimodular continuous-phase CCS, which uses a convolution-based algorithm to jointly shape the AAFs and CAFs for MIMO radar.
Although computationally tractable, these transmit-only approaches rely entirely on matched filtering, which inherently bounds their maximum achievable sidelobe suppression.

\textit{2) Joint transmit--receive design:} Jointly optimizing the transmit waveforms and mismatched receive filters offers greater flexibility for sidelobe suppression at the cost of SNR loss.
For Doppler-resilient GCP waveforms, Dang~et~al.~\cite{Dang2020Coordinating,Dang2012Coordinating} proposed a binomial design (BD) that coordinates the transmit order of GCP sub-pulses and the receive filter weights so that their collective ambiguity function contributions suppress range sidelobes within a prescribed Doppler band.
Wang~et~al.~\cite{Wang2021NullSpace} further extended the BD scheme by constructing a null-space-based (NS) approach, which projects the receive filter onto the null space of the interference subspace to suppress both AAF and CAF sidelobes.
For Doppler-resilient CCS waveforms,
Wang~et~al.~\cite{Wang2022JR} introduced an MM-based alternating optimization framework for the joint design of Doppler-tolerant complementary sequences and receiving filters.
Chen~et~al.~\cite{Chen2023CCS} further extended this approach by designing unimodular orthogonal CCS and using SQUAREM acceleration, minimizing both the complementary integrated sidelobe level and the complementary integrated isolation level over a prescribed Doppler interval.
However, both methods assume continuous-phase sequences, which require high-precision phase shifters and are less practical for hardware implementation than discrete-phase designs.
To the best knowledge of the authors, only in ~\cite{Ma2026SQNGD} Ma~et~al. proposed a soft-quantization network with gradient descent (SQNGD) framework for MIMO radars to address the discrete-phase constraint, representing the first discrete-phase CCS joint Tx/Rx design.
Nevertheless, the achievable peak sidelobe suppression remains limited, with a reported  local maximum normalized sidelobe level (LMNSL) of approximately $-43$\,dB in Doppler interval $[-0.5, 0.5]$, indicating considerable room for improvement.

To address these challenges, this paper proposes an adaptive optimization framework for the joint design of doppler-resilient discrete phase complementary sequence waveforms (DPCSWs)  and receive filters for multichannel radars. The main contributions of this article are summarized as follows:
\begin{itemize}

\item \textbf{In this paper,  an adaptive framework of designing Doppler resilient discrete-phase waveforms and receive filters is proposed.} The problem of designing DPCSWs and receiving filters are formulated as a non-convex MOOP,
 which minimizes local mean sidelobe level (LMSL), local maximum normalized sidelobe level (LMNSL), and signal-to-noise ratio loss (SNRL). The proposed framework is adaptive since the weights of multiple objectives can be dynamically adjusted according to practical needs. By flexibly adjusting the weights of different optimization objectives, non-dominated solution sets of discrete-phase waveforms  and  receiving filters with preferences for LMSL, LMNSL and SNRL  metrics can be obtained. These solution sets form the Pareto front, helping engineers select different waveforms of reaching the trade-offs among these metrics.

\item \textbf{An alternating iterative scheme is proposed to solve the MOOP that combines the MM, CD methods and PSL-tracking iterative reweighted optimization (PTIRO).} The MM algorithm is employed at the receiver to optimize the receive filters, while the CD is used at the transmitter to design the DPCSWs. The MM and CD algorithms execute alternately during optimization. For PTIRO, a sidelobe control matrix for the ambiguity function is constructed, where the elements in the matrix represent the penalty weights on the corresponding delay-Doppler cells. Besides, a log-sum-exp (LSE) technique was incorporated to ensure a smooth reduction in PSL values and avoid abrupt fluctuations.

\item \textbf{Numerical results validate the effectiveness of the proposed framework and algorithms.} It is shown that the proposed algorithm achieves an LMNSL of $-55.94$\,dB and an LMSL of $-64.36$\,dB for delay indices in $[-25, 25]$ and normalized Doppler frequencies in $[-0.5, 0.5]$. Compared to the SOTA MMCD benchmark~\cite{Chen2024DPSW}, the proposed framework reduces the LMNSL and LMSL by approximately $20.8$\,dB and $16.6$\,dB, respectively. Compared to the SQNGD method~\cite{Ma2026SQNGD}, the proposed
framework further reduces the LMNSL and LMSL by approximately $12.9$\,dB and $16.4$ dB, respectively, while
maintaining the same SNRL of $0.5$\,dB and other system parameter  settings.

\item \textbf{To improve the computational efficiency of the algorithm, both the FFT-based acceleration mode and  SQUAREM  are incorporated into the proposed framework.} Ablation experiments confirm that the combined FFT and SQUAREM strategy reduces the total convergence time from $15{,}240$\,s to $9{,}020$\,s, over $40\%$ reduction compared with a non-accelerated direct-computation baseline.
\end{itemize}

\textit{Notation:} Throughout this paper, boldface uppercase and lowercase letters denote matrices and vectors, respectively. $\mathbb{C}$ and $\mathbb{R}$ represent the sets of complex and real numbers. The superscript $(\cdot)^{\mathsf{H}}$ denotes the conjugate transpose, ${\mathsf T}$ denotes transpose, and $(\cdot)^*$ denotes the complex conjugate of a scalar. The superscript $(\cdot)^\star$ denotes the optimal value of an optimization variable. $\|\cdot\|_2$ is the Euclidean $\ell_2$-norm of a vector, $\|\cdot\|_F$ denotes the Frobenius norm of a matrix, $|\cdot|$ denotes the modulus of a complex number or the absolute value of a scalar, and $\#(\cdot)$ denotes the cardinality of a finite set. $\odot$ denotes the element-wise Hadamard product. $\mathrm{Diag}(\mathbf{x})$ is a diagonal matrix with the entries of $\mathbf{x}$ on its main diagonal.

\section{SYSTEM MODEL AND PROBLEM FORMULATION}
\label{sec:system_model}
\subsection{System Model}

Consider a multichannel radar system with $M$ transmit/receive channels. Each channel transmits a subpulse train consist of multiple complementary pulses, referred to here as a CCS waveform. The waveform contains $K_p$ subpulses, each with $N$ active entries. Following the zero-padded stacked CCS representation \cite{Chen2023CCS,Dang2012Coordinating}, each effective subpulse is followed by $N-1$ zeros. For channel $m$,
\begin{equation}
\boldsymbol{u}_m=[\boldsymbol{x}_{m,1}^{\mathsf T},\mathbf{0}_{N-1}^{\mathsf T},\ldots,\boldsymbol{x}_{m,K_p}^{\mathsf T},\mathbf{0}_{N-1}^{\mathsf T}]^{\mathsf T},
\label{eq:stacked_ccs}
\end{equation}
where $\boldsymbol{x}_{m,k}$ is the $k$th active subpulse transmitted by channel $m$, and $\boldsymbol{u}_m\in\mathbb{C}^{L_s}$ is the stacked CCS waveform, where $L_s=K_p(2N-1)$. The vector $\mathbf{0}_{N-1}\in\mathbb{C}^{N-1}$ represents the zero-padding segment. The superscript ${\mathsf T}$ denotes transpose. %
 Both vectors have length $L_s=K_p(2N-1)$ and contain $N_u=NK_p$ active entries. The insertion of $N-1$ zeros prevents overlap between adjacent effective subpulses. %
 The delay index is $n\in\{-(N-1),\ldots,N-1\}$.
Let $\mathbf{U}\in\mathbb{C}^{M\times L_s}$ denote the transmit-waveform matrix, whose $m$th row is $\boldsymbol{u}_m^{\mathsf T}\in\mathbb{C}^{1\times L_s}$, and let $\mathbf{V}\in\mathbb{C}^{L_s\times M}$ denote the receive-filter matrix, whose $m$th column is $\boldsymbol{v}_m\in\mathbb{C}^{L_s}$. A binary mask $\boldsymbol{c}\in\{0,1\}^{L_s}$ indicates the active-entry and zero-padding positions, where $c_i=1$ denotes an active-entry position and $c_i=0$ denotes a zero-padding position.

At active positions, the transmit entries are drawn from the discrete-phase alphabet $\Omega$, denoted as
\begin{equation}
\Omega = \left\{ \exp\left( \mathrm j\frac{2\pi\ell}{L_\phi} \right) \mid \ell = 0,1,\ldots,L_\phi-1 \right\},
\label{eq:Omega}
\end{equation}
 \cite{He2017DiscretePhase}.
Let $(\boldsymbol u_m)_i$ and $(\boldsymbol v_m)_i$ denote the $i$th entries of $\boldsymbol u_m$ and $\boldsymbol v_m$, respectively. At each active-entry position, $c_i=1$ and $(\boldsymbol u_m)_i$ is selected from $\Omega$. At each zero-padding position, $c_i=0$ and both $(\boldsymbol u_m)_i$ and $(\boldsymbol v_m)_i$ are zero. The entries of $\boldsymbol v_m$ at active-entry positions are continuous complex values.%

 For the normalized Doppler interval $[-f_{\max},f_{\max}]$, where $f_{\max}>0$ is the maximum normalized Doppler shift, $f_q$ is uniformly sampled as
\begin{equation}
f_q=-f_{\max}+\frac{2qf_{\max}}{Q-1},\qquad q=0,\ldots,Q-1.
\label{eq:doppler_grid}
\end{equation}

The normalized Doppler shifts are denoted by $f_q$, where $q\in\{0,\ldots,Q-1\}$ is the index of Doppler  sample, $Q$ is the number of Doppler samples, and $f_q=f_D T_r$, where $f_D$ is the Doppler frequency, and $T_r$ is the pulse repetition interval.

Only the inter-pulse Doppler is considered. The intra-pulse Doppler is neglected. For waveform entry $i$, let
\begin{equation}
k=\left\lfloor\frac{i}{2N-1}\right\rfloor.
\label{eq:subpulse_index}
\end{equation}
The value $k$ is the subpulse index of the $i$th waveform entry. The floor operator $\left\lfloor.\right\rfloor$ rounds its argument down to the nearest integer. The symbol $\mathrm j$ denotes the imaginary unit. Define $\mathbf{D}_q=\mathrm{Diag}(\boldsymbol{d}_q)$ by
\begin{equation}
(\boldsymbol d_q)_i=c_i\exp\left(\mathrm j2\pi f_q(k+1)\right),
\qquad i=0,\ldots,L_s-1,
\label{eq:Dq_def}
\end{equation}
where $c_i=0$ at each zero-padding position. The operator $\operatorname{Diag}(\boldsymbol d_q)$ forms a diagonal matrix whose main diagonal contains the entries of $\boldsymbol d_q$. Therefore, $\mathbf D_q\in\mathbb C^{L_s\times L_s}$.
The delay-shift matrix $\mathbf J_n\in\mathbb R^{L_s\times L_s}$ is defined by
\begin{equation}
[\mathbf J_n]_{r,e}=
\begin{cases}
1, & r-e=n,\\
0, & \text{otherwise}.
\end{cases}
\label{eq:Jn_def}
\end{equation}
Here, $[\mathbf J_n]_{r,e}$ is the element in row $r$ and column $e$ of $\mathbf J_n$. The row index $r$ and column index $e$ range from $0$ to $L_s-1$.
The discrete AF between transmit channel $m_1$ and receive channel $m_2$ is
\begin{equation}
A_{m_1,m_2}(n,f_q) = \boldsymbol{v}_{m_2}^{\mathsf{H}} \mathbf{J}_n \mathbf{D}_q \boldsymbol{u}_{m_1}, \quad m_1,m_2 \in \{1,\ldots,M\}.
\label{eq:AF_def}
\end{equation} where $\boldsymbol{v}_{m_2}^{\mathsf{H}}$ is the Hermitian transpose of the receive filter for channel $m_2$, and $n\in\{-(N-1),\ldots,N-1\}$ is the delay index. The delay ROI is $\mathcal K\subseteq\{-(N-1),\ldots,N-1\}$. Within $\mathcal K$, shifting the complete zero-padded pulse train by $\mathbf J_n$ and coherently summing the outputs is equivalent to coherently summing the shifted correlation outputs of all subpulses.

\subsection{Problem Formulation}

The weighted integrated sidelobe level (WISL) within the local delay--Doppler ROI is discuss sidelobe metric \cite{Song2016MMCD,Raei2023WISL}. Given weights of AF $w_{m_1,m_2}(n,f_q) \geq 0$ collected in the weight vector $\mathbf{w}$, it is defined as
\begin{equation}
\begin{aligned}
\mathrm{WISL}(\mathbf{U},\mathbf{V})
&= \sum_{m_1=1}^{M} \sum_{m_2=1}^{M} \sum_{q=0}^{Q-1}
\sum_{n \in \mathcal{K}} w_{m_1,m_2}(n,f_q) \\
&\quad \times \left| A_{m_1,m_2}(n,f_q) \right|^2.
\end{aligned}
\label{eq:WISL_def}
\end{equation}
The initial weight value is
\begin{equation}
w_{m_1,m_2}(n,f_q)=
\begin{cases}
0, & m_1=m_2,\ n=0,\\
\eta_{\mathrm c}, & m_1\neq m_2,\ n=0,\\
1, & n\neq0,\ n\in\mathcal{K},\ q\in\{0,\ldots,Q-1\},\\
0, & \text{otherwise},
\end{cases}
\label{eq:baseline_weight}
\end{equation}
Here, $\eta_{\mathrm c}\geq1$ is the weight for a zero-delay cross-channel sample. PTIRO updates the sidelobe weights during the outer iterations.

For a nominal SNRL$\mu$ in dB, the mainlobe amplitude is
\begin{equation}
a = N_u10^{-\mu/20}.
\label{eq:atar_def}
\end{equation}
The penalty of mainlobe term is
\begin{equation}
G(\mathbf{U},\mathbf{V}) = \sum_{m=1}^{M} \left| \boldsymbol{v}_m^{\mathsf{H}} \boldsymbol{u}_m - a \right|^2.
\label{eq:mainlobe_penalty}
\end{equation}
Thus, $\mu$ specifies a mainlobe level. It is not a hard SNRL constraint\cite{Stoica2009Mismatched,Wu2018TxRxMM}.

The objective function for simultaneously optimizing WISL and SNRL is defined as:
\begin{equation}
F(\mathbf{U},\mathbf{V})=\mathrm{WISL}(\mathbf{U},\mathbf{V})+\lambda G(\mathbf{U},\mathbf{V}).
\label{eq:J_def}
\end{equation}
where $\lambda$ is a penalty parameter and $\lambda\geq0$. The optimization problem is
\begin{equation}
\begin{aligned}
\min_{\mathbf{U},\,\mathbf{V}}\quad
& F(\mathbf{U},\mathbf{V}) \\
\text{s.t.}\quad
& (\boldsymbol u_m)_i\in\Omega,
&\ c_i=1, \\
& (\boldsymbol u_m)_i=0,
& c_i=0, \\
& (\boldsymbol v_m)_i=0,
&\ c_i=0, \\
& \|\boldsymbol{v}_m\|_2^2 = N_u.
&
\end{aligned}
\label{eq:opt_problem}
\end{equation}

At outer iteration $t$, $\mathbf w^{(t)}$ and $\lambda^{(t)}$ are fixed. The receive-filter entries at active positions are continuous complex values.

After updating $\mathbf U$ and $\mathbf V$, the weight vector and penalty  are adjusted by the PSL-tracking and adaptive trade-off rules described in Section~\ref{sec:algorithm}.

\section{PROPOSED ALGORITHMS}
\label{sec:algorithm}
The superscript $(t)$ denotes the outer-iteration index, and the superscript $(0)$ denotes the initial value. Thus, $\mathbf U^{(0)}$, $\mathbf V^{(0)}$, $\mathbf w^{(0)}$, and $\lambda^{(0)}$ are the initial transmit-waveform matrix, receive-filter matrix, weight vector, and penalty parameter, respectively. The proposed method alternately updates the receive filters and transmit waveforms. At outer iteration $t$, the weight vector $\mathbf w^{(t)}$ and penalty parameter $\lambda^{(t)}$ are fixed. The receive filters are updated by MM algorithm, and the transmit waveforms are updated by CD algorithm. The weight vector and penalty parameter are then updated for the next outer iteration. Algorithm~\ref{alg:mmcd_ccs} shows the overall procedure, where $I_{\max}$ denotes the maximum number of outer iterations, and $T_{\mathrm{psl}}$ denotes the update interval of the PTIRO weights in terms of outer iterations.

\subsection{Alternating Iteration Framework}
\begin{algorithm}[!t]
\footnotesize
\caption{MM--CD Alternating Iteration Algorithm
and PTIRO Algorithm}
\label{alg:mmcd_ccs}
\begin{algorithmic}[1]
\REQUIRE $\mathbf U^{(0)}$, $\mathbf V^{(0)}$, $\mathbf w^{(0)}$,
$\lambda^{(0)}$, $I_{\max}$, and $T_{\mathrm{psl}}$
\ENSURE Updated $\mathbf U$ and $\mathbf V$
\STATE Set $P=0$.
\FOR{$t=0$ \TO $I_{\max}-1$}
    \STATE Update $\mathbf V^{(t+1)}$ using \eqref{eq:mm_v_update}.
    \STATE Apply SQUAREM when it is enabled.
    \FOR{$m_1=1$ \TO $M$}
        \STATE Update $\boldsymbol u_{m_1}^{(t+1)}$ using
        \textsc{OptimizeSequenceCD} for channel $m_1$.
    \ENDFOR
    \STATE Compute $W^{(t+1)}$ and $G^{(t+1)}$ using \eqref{eq:Wt_Gt}.
    \IF{$(t+1)\bmod T_{\mathrm{psl}}=0$}
        \STATE Update $\mathbf w^{(t+1)}$ using \eqref{eq:w_focus}.
    \ELSE
        \STATE Set $\mathbf w^{(t+1)}=\mathbf w^{(t)}$.
    \ENDIF
    \STATE Update $\lambda^{(t+1)}$ using \eqref{eq:log_lambda_update}.
    \STATE Compute the relative changes of WISL, the mainlobe penalty,
    and the receive-filter matrix.
    \IF{no transmit entry is updated and all three relative changes are below $10^{-6}$}
        \STATE Set $P=P+1$.
    \ELSE
        \STATE Set $P=0$.
    \ENDIF
    \IF{either $t+1=I_{\max}$, or at least 30 outer iterations have been completed and $P\ge30$}
        \STATE Stop the algorithm.
    \ENDIF
\ENDFOR
\STATE \textbf{return} $\mathbf U$ and $\mathbf V$
\end{algorithmic}
\end{algorithm}

Here, $P$ is the number of consecutive outer iterations that satisfy the stopping condition. The algorithm stops after 30 consecutive iterations satisfy this condition.

The active entries of $\mathbf U^{(0)}$ are randomly selected from $\Omega$. The active entries of $\mathbf V^{(0)}$ are complex Gaussian variables and satisfy $\|\boldsymbol v_m^{(0)}\|_2^2=N_u$.

\subsection{MM algorithm for Updating receiving filters}
\label{subsec:mm_update_v}

With $\mathbf U^{(t)}$ fixed, the Doppler-modulated waveform is
\begin{equation}
\boldsymbol{x}_{m_1,q}
=
\mathbf D_q\boldsymbol{u}_{m_1},
\qquad
m_1=1,\ldots,M,\quad q=0,\ldots,Q-1.
\label{eq:x_m1q}
\end{equation}

Following the MM derivation in~\cite{Chen2024DPSW}, the WISL term is a quadratic function of each receive filter when $\mathbf U^{(t)}$ is fixed. The MM step forms the driving vector of $\boldsymbol v_m$ from the weighted AF values. For transmit channel $m_1$, receive channel $m$, and Doppler sample $f_q$, the Toeplitz matrix
$\mathbf R_{m_1,m,q}\in\mathbb C^{L_s\times L_s}$
stores the product of the WISL weight and the conjugate AF value at each delay. Its product with $\boldsymbol x_{m_1,q}$ gives the WISL contribution to the driving vector in \eqref{eq:g_drive}. Therefore, the element of $\mathbf R_{m_1,m,q}$  is

\begin{equation}
\begin{aligned}
\relax[\mathbf R_{m_1,m,q}]_{r,e}
&=w_{m_1,m}(r-e,f_q)
\left(A_{m_1,m}(r-e,f_q)\right)^*,\\
&\qquad r,e=0,\ldots,L_s-1.
\end{aligned}
\label{eq:R_def}
\end{equation}

Here, $r$ and $e$ are the row and column indices, respectively. The weight is zero when $r-e\notin\mathcal K$. The AF in \eqref{eq:R_def} is evaluated using $\mathbf U^{(t)}$ and $\mathbf V^{(t)}$.

For delay $n$, let $\chi(n)$ denote the number of active entries that overlap after a shift of $n$. It is given by
\begin{equation}
\chi(n)=\sum_{i=0}^{L_s-1}c_i c_{i+n},
\label{eq:active_overlap}
\end{equation}
where $c_{i+n}=0$ when $i+n$ is outside the waveform length. The MM curvature bound is
\begin{equation}
\gamma_{m_1,m,q}
=
\max_{n\in\mathcal K}
\left\{
w_{m_1,m}(n,f_q)\chi(n)
\right\}.
\label{eq:gamma_def}
\end{equation}

The updated receive filter is
\begin{equation}
\boldsymbol v_m^{(t+1)}
=
-\sqrt{N_u}\,
\frac{\tilde{\boldsymbol g}_m}
{\|\tilde{\boldsymbol g}_m\|_2}.
\label{eq:mm_v_update}
\end{equation}
where
\begin{equation}
\begin{aligned}
\boldsymbol g_m
={}&
\sum_{m_1=1}^{M}\sum_{q=0}^{Q-1}
\left(
\mathbf R_{m_1,m,q}
\boldsymbol x_{m_1,q}
-
\gamma_{m_1,m,q}
N_u\boldsymbol v_m
\right) \\
&-
\lambda a\boldsymbol u_m.
\end{aligned}
\label{eq:g_drive}
\end{equation}
and
\begin{equation}
\tilde{\boldsymbol g}_m
=
\boldsymbol g_m\odot\boldsymbol c.
\label{eq:g_tilde}
\end{equation}
Here, the vector $\boldsymbol g_m$ follows the MM construction in~\cite{Chen2024DPSW}. The operator $\odot$ denotes element-wise multiplication. Therefore, $\tilde{\boldsymbol g}_m$ keeps the entries of $\boldsymbol g_m$ at active-entry positions and sets its entries at zero-padding positions to zero.

The Toeplitz-vector product
$\mathbf R_{m_1,m,q}\boldsymbol x_{m_1,q}$
in \eqref{eq:g_drive} is evaluated by FFT.

To accelerate the MM receive-filter update, the SQUAREM scheme \cite{Varadhan2008SQUAREM} is applied. An extrapolated receive-filter matrix is accepted only when the fixed $w$ and fixed $\lambda$ inner objective does not increase. Otherwise, the MM update in \eqref{eq:mm_v_update} is retained.

\subsection{CD algorithm for updating DPCSWs}
\label{subsec:cd_update_u}

With $\mathbf V$ fixed, the transmit waveforms are updated by entry-wise CD. Each CD step selects one active-entry position $\tau$ with $c_\tau=1$. All other transmit entries remain fixed during this step.

The selected transmit entry is
\begin{equation}
x=(\boldsymbol u_{m_1})_\tau.
\label{eq:current_entry}
\end{equation}
Here, $\tau$ is the selected active-entry position, and $(\boldsymbol u_{m_1})_\tau$ is the entry at this position.

For a candidate entry value $z\in\Omega$, the AF obtained with $z$ is
\begin{equation}
A_{m_1,m_2}(n,f_q)
=
h_{m_2,q,n}z+b_{m_2,q,n}.
\label{eq:affine_AF}
\end{equation}
The coefficient of $z$ and the fixed part are
\begin{equation}
\begin{aligned}
h_{m_2,q,n}
&=
(\boldsymbol v_{m_2})_{\tau+n}^*(\boldsymbol d_q)_\tau, \\
b_{m_2,q,n}
&=
A_{m_1,m_2}(n,f_q)
-
h_{m_2,q,n}x.
\end{aligned}
\label{eq:h_b_defs}
\end{equation}
Here, $A_{m_1,m_2}(n,f_q)$ is the AF before updating the selected entry. The coefficient $h_{m_2,q,n}$ multiplies the candidate entry, and $b_{m_2,q,n}$ is independent of the candidate entry. If $\tau+n$ is outside the waveform length, $h_{m_2,q,n}$ is zero.

For transmit channel $m_1$, the zero-delay auto-channel  response is
\begin{equation}
\sigma_{m_1}
=
\boldsymbol v_{m_1}^{\mathsf H}\boldsymbol u_{m_1}.
\label{eq:current_mainlobe_response}
\end{equation}
The value $\sigma_{m_1}$ is used to evaluate the mainlobe term for each candidate entry.

Only the objective terms that vary with $z$ are considered when updating the selected entry. The updated entry is
\begin{equation}
\begin{aligned}
(\boldsymbol u_{m_1})_\tau^\star
&=\arg\min_{z\in\Omega}\Bigg(\\
&\qquad\sum_{m_2=1}^{M}\sum_{q=0}^{Q-1}\sum_{n\in\mathcal K}
w_{m_1,m_2}(n,f_q)\\
&\qquad\times\left|h_{m_2,q,n}z+b_{m_2,q,n}\right|^2\\
&\qquad+\lambda\left|\sigma_{m_1}+(z-x)(\boldsymbol v_{m_1})_\tau^*-a\right|^2
\Bigg).
\end{aligned}
\label{eq:CD_update}
\end{equation}
The first term suppresses the weighted AF values. The second term controls the mainlobe response. The value $a$ is the mainlobe amplitude defined in \eqref{eq:atar_def}.

Let $z^\star$ be the selected value in \eqref{eq:CD_update}. The entry change is $\Delta=z^\star-x$. After the entry update, the cached mainlobe response is
\begin{equation}
\sigma_{m_1}^{\prime}
=
\sigma_{m_1}
+
(\boldsymbol v_{m_1})_\tau^*\Delta.
\label{eq:s_increment}
\end{equation}

The cached AF value is
\begin{equation}
A_{m_1,m_2}^{\prime}(n,f_q)
=
A_{m_1,m_2}(n,f_q)
+
(\boldsymbol v_{m_2})_{\tau+n}^*
(\boldsymbol d_q)_\tau\Delta.
\label{eq:A_increment}
\end{equation}
The superscript $\prime$ identifies the cached value after the selected entry is updated. These updates are applied to all receive channels, Doppler samples, and delay values in $\mathcal K$. If $\tau+n$ is outside the waveform length, $(\boldsymbol v_{m_2})_{\tau+n}$ is set to zero.

\begin{algorithm}[!t]
\footnotesize
\caption{CD Algorithm for Updating $\boldsymbol u_{m_1}$}
\label{alg:cd_ccs}
\begin{algorithmic}[1]
\REQUIRE $m_1$, $\boldsymbol u_{m_1}$, $\mathbf V$, $\mathbf w$, $\lambda$,
$\{\mathbf D_q\}_{q=0}^{Q-1}$, $\mathcal K$, $\boldsymbol c$, $\Omega$,
$a$, and $S_{\max}$, where $S_{\max}$ is the maximum number of CD sweeps.
\ENSURE Updated $\boldsymbol u_{m_1}$
\STATE Cache $A_{m_1,m_2}(n,f_q)$ for all $m_2$, $q$, and $n\in\mathcal K$.
\STATE Compute $\sigma_{m_1}=\boldsymbol v_{m_1}^{\mathsf H}\boldsymbol u_{m_1}$.
\FOR{$s=1$ \TO $S_{\max}$}
    \FOR{each $\tau$ satisfying $c_\tau=1$}
        \STATE Set $x=(\boldsymbol u_{m_1})_\tau$.
        \STATE Compute $h_{m_2,q,n}$ and $b_{m_2,q,n}$ using \eqref{eq:h_b_defs}.
        \STATE Find $z^\star$ using \textsc{OptimizeEntryFFT} with
        $\{h_{m_2,q,n},b_{m_2,q,n}\}$, $\sigma_{m_1}$, $x$,
        $(\boldsymbol v_{m_1})_\tau$, $a$, $\mathbf w$, and $\lambda$.
        \IF{$z^\star\neq x$}
            \STATE Set $\Delta=z^\star-x$.
            \STATE Update $(\boldsymbol u_{m_1})_\tau$ to $z^\star$.
            \STATE Update $\sigma_{m_1}$ using \eqref{eq:s_increment}.
            \STATE Update the cached AF values using \eqref{eq:A_increment}.
        \ENDIF
    \ENDFOR
\ENDFOR
\STATE Apply the mask $\boldsymbol c$ to $\boldsymbol u_{m_1}$.
\STATE \textbf{return} $\boldsymbol u_{m_1}$
\end{algorithmic}
\end{algorithm}

Algorithm~\ref{alg:entry_fft} evaluates the objective values of all $L_\phi$ candidate phase values in $\Omega$ by FFT. For one AF sample, the candidate-dependent term has the form $|hz+b|^2$. The $\ell$th FFT output gives the objective value for the candidate phase $z_\ell=\exp(\mathrm j2\pi\ell/L_\phi)$. Therefore, one FFT evaluates all phase candidates for one AF sample. The algorithm adds these values over all AF samples and selects the candidate with the smallest total score.

\begin{algorithm}[!t]
\footnotesize
\caption{FFT Acceleration Algorithm}
\label{alg:entry_fft}
\begin{algorithmic}[1]
\REQUIRE $m_1$, $\{h_{m_2,q,n},b_{m_2,q,n}\}$, $\sigma_{m_1}$, $x$,
$(\boldsymbol v_{m_1})_\tau$, $a$, $\mathbf w$, $\lambda$,
$\mathcal K$, and $L_\phi$
\ENSURE $z^\star\in\Omega$
\STATE Initialize $\boldsymbol\psi\in\mathbb R^{L_\phi}$ as an all-zero score vector,
where $\boldsymbol\psi$ stores the scores of all discrete phase candidates.
\FOR{$m_2=1$ \TO $M$}
    \FOR{$q=0$ \TO $Q-1$}
        \FOR{each $n\in\mathcal K$}
            \STATE Form $\boldsymbol y\in\mathbb C^{L_\phi}$ with
            $y[0]=h_{m_2,q,n}$, $y[1]=b_{m_2,q,n}$,
            and all remaining entries equal to zero,
            where $y[\ell]$ denotes the $\ell$th entry of $\boldsymbol y$.
            \STATE Add
            $w_{m_1,m_2}(n,f_q)
            \left|\operatorname{FFT}(\boldsymbol y)\right|^2$
            to $\boldsymbol\psi$,
            where the squared magnitude is computed entry by entry.
        \ENDFOR
    \ENDFOR
\ENDFOR
\STATE Form $\boldsymbol y_0\in\mathbb C^{L_\phi}$ with
$y_0[0]=(\boldsymbol v_{m_1})_\tau^*$,
$y_0[1]=\sigma_{m_1}-x(\boldsymbol v_{m_1})_\tau^*-a$,
and all remaining entries equal to zero,
where $\boldsymbol y_0$ is the FFT input for the mainlobe term.
\STATE Add
$\lambda\left|\operatorname{FFT}(\boldsymbol y_0)\right|^2$
to $\boldsymbol\psi$.
\STATE Find
$\ell^\star=
\arg\min_{\ell\in\{0,\ldots,L_\phi-1\}}
\psi[\ell]$,
where $\ell$ is the candidate phase index.
\STATE Set
$z^\star=\exp(\mathrm j2\pi\ell^\star/L_\phi)$.
\STATE \textbf{return} $z^\star$
\end{algorithmic}
\end{algorithm}

\subsection{PTIRO Algorithm}
\label{subsec:psl_mechanism}
PTIRO updates the weights of the sidelobe samples. The sidelobe index set is
\begin{equation}
\mathcal S
=
\left\{
(m_1,m_2,n,q)
\ \middle|\
\begin{array}{l}
m_1,m_2\in\{1,\ldots,M\}, \\
n\in\mathcal K,\quad q\in\{0,\ldots,Q-1\}, \\
m_1\neq m_2\ \text{or}\ n\neq0
\end{array}
\right\}.
\label{eq:S_def}
\end{equation}
where each element of $\mathcal S$ is an index tuple of one sidelobe AF sample.

The zero-Doppler grid index is
\begin{equation}
q_0
=
\arg\min_{q\in\{0,\ldots,Q-1\}}
\operatorname{abs}(f_q).
\label{eq:zero_doppler_index}
\end{equation}
where $\operatorname{abs}(f_q)$ is the absolute value of the real-valued
normalized Doppler shift $f_q$.

The reference AF magnitude is
\begin{equation}
A_0
=
\max_{m\in\{1,\ldots,M\}}
\left|
A_{m,m}(0,f_{q_0})
\right|.
\label{eq:mainlobe_reference}
\end{equation}
where $\left|\cdot\right|$ denotes the magnitude of a complex value.

For $\nu=(m_1,m_2,n,q)\in\mathcal S$, the normalized sidelobe magnitude is
\begin{equation}
\xi_\nu
=
\frac{
\left|
A_{m_1,m_2}(n,f_q)
\right|
}{
A_0
}.
\label{eq:normalized_sidelobe}
\end{equation}

The softmax-normalized sidelobe reweighting coefficient is
\begin{equation}
p_\nu
=
\frac{
\exp(\kappa\xi_\nu)
}{
\displaystyle
\sum_{\tilde{\nu}\in\mathcal{S}}
\exp(\kappa\xi_{\tilde{\nu}})
},
\qquad
\nu\in\mathcal{S}.
\label{eq:softmax_pi}
\end{equation}
Here, $p_\nu$ is the normalized reweighting coefficient assigned to
sidelobe sample $\nu$, and $\tilde{\nu}$ is a dummy index that
enumerates all sidelobe samples in $\mathcal{S}$. The parameter
$\kappa>0$ controls the concentration of the reweighting coefficients:
a larger $\kappa$ allocates a larger coefficient to samples with larger
normalized sidelobe magnitudes.

The weight update is
\begin{equation}
w_\nu^{(t+1)}
=
\min
\left\{
w_{\max},
(1-\delta)w_\nu^{(t)}
+
\delta w_\nu^{(0)}
+
\rho p_\nu
\right\},
\qquad
\nu\in\mathcal S.
\label{eq:w_focus}
\end{equation}
where $w_\nu^{(t)}$ is the weight of sidelobe sample $\nu$ at outer iteration
$t$, and $w_\nu^{(0)}$ is its initial weight.
The parameter $\delta\in(0,1)$ controls the decay toward the initial weight. The parameter $\rho>0$ is the update step size, and $w_{\max}>0$ is the maximum weight.
The auto-channel zero-delay weights remain zero.
The weight update is performed every $T_{\mathrm{psl}}=5$ outer iterations.
In the experiments, the empirical parameter values are $\kappa=40$,
$\rho=80$, $\delta=0.05$, and $w_{\max}=10^6$.

\subsection{Adaptive Trade-off between SNR and WISL}

After the receive-filter and waveform updates, the two objective terms are
\begin{equation}
\begin{aligned}
W^{(t+1)}
&=
\mathrm{WISL}
\left(
\mathbf U^{(t+1)},
\mathbf V^{(t+1)}
\right), \\
G^{(t+1)}
&=
G
\left(
\mathbf U^{(t+1)},
\mathbf V^{(t+1)}
\right).
\end{aligned}
\label{eq:Wt_Gt}
\end{equation}
Here, $W^{(t+1)}$ is the WISL value defined in
\eqref{eq:WISL_def}. It is evaluated using the weight vector
$\mathbf w^{(t)}$.
The value $G^{(t+1)}$ is the mainlobe penalty defined in
\eqref{eq:mainlobe_penalty}.

The exponential moving averages are
\begin{equation}
\begin{aligned}
\bar W^{(t+1)}
&=
\beta\bar W^{(t)}
+
(1-\beta)W^{(t+1)}, \\
\bar G^{(t+1)}
&=
\beta\bar G^{(t)}
+
(1-\beta)G^{(t+1)}.
\end{aligned}
\label{eq:EMA_WG}
\end{equation}
Here, $\bar W^{(t+1)}$ and $\bar G^{(t+1)}$ are smoothed values of
$W^{(t+1)}$ and $G^{(t+1)}$.
The parameter $\beta\in(0,1)$ is the averaging factor.
A larger $\beta$ gives more weight to earlier iterations.
At the first outer iteration,
$\bar W^{(1)}=W^{(1)}$ and $\bar G^{(1)}=G^{(1)}$.

The penalty parameter is updated as
\begin{equation}
\begin{aligned}
\log
\left(
\lambda^{(t+1)}+\epsilon
\right)
={}&
(1-\eta)
\log
\left(
\lambda^{(t)}+\epsilon
\right) \\
&+
\eta
\log
\left[
\left(
\frac{
\bar G^{(t+1)}+\epsilon
}{
\bar W^{(t+1)}+\epsilon
}
\right)^\alpha
+
\epsilon
\right].
\end{aligned}
\label{eq:log_lambda_update}
\end{equation}
Here, the ratio $\bar G^{(t+1)}/\bar W^{(t+1)}$ compares the mainlobe
penalty with the WISL value.
A large ratio increases $\lambda$ and gives more emphasis to the mainlobe
penalty in the next outer iteration.
The parameter $\alpha\in(0,1]$ controls the sensitivity to this ratio.
The parameter $\eta\in(0,1]$ controls the update speed of $\lambda$.
The constant $\epsilon>0$ prevents division by zero and the logarithm of
zero.
In the experiments, $\beta=0.9$, $\eta=0.3$, $\alpha=0.5$, and
$\epsilon=10^{-12}$.
The value of $\lambda$ is limited to the interval $[0.1,2000]$.

\subsection{Complexity Analysis}
\label{subsec:complexity}

Let $K_d=|\mathcal K|$ denote the number of delay samples in the delay ROI. %

For $I_{\max}$ outer iterations, the total computational complexity is $
\mathcal O
\left(
I_{\max}M^2Q
\left(
L_s\log L_s
+
N_uK_dL_\phi\log L_\phi
\right)
\right).$

where $I_{\max}$ is the maximum number of outer iterations. The first term is the cost of the MM receive-filter update, and the second term is the cost of the CD transmit-waveform update.

The weight array and the cache that stores the AF values determine the main memory cost, which is
$\mathcal O
\left(
M^2QL_s
+
MQL_s
+
(M+Q)L_s
\right).$

\section{NUMERICAL RESULTS AND ANALYSIS}
\label{sec:results}
Numerical experiments are conducted to evaluate the effectiveness of proposed framework. In  \eqref{subsec:param_study},  effects of different system parameters on LMSL and LMNSL of AAFs and CAFs are discussed. In \eqref{subsec:comparison},  the comparisons among proposed framework and  SOTA in terms of sidelobe suppression and convergence analysis are discussed. All experiments are run on a workstation equipped with an Intel Core i9-13900 CPU and an NVIDIA GeForce RTX 4050 GPU, using Python 3.7.

\subsection{Effects of Different System Parameters on LMSL and LMNSL of AAFs and CAFs}
\label{subsec:param_study}
\begin{figure*}[!t]
    \centering

    \subfloat[]{
        \includegraphics[width=0.23\linewidth]{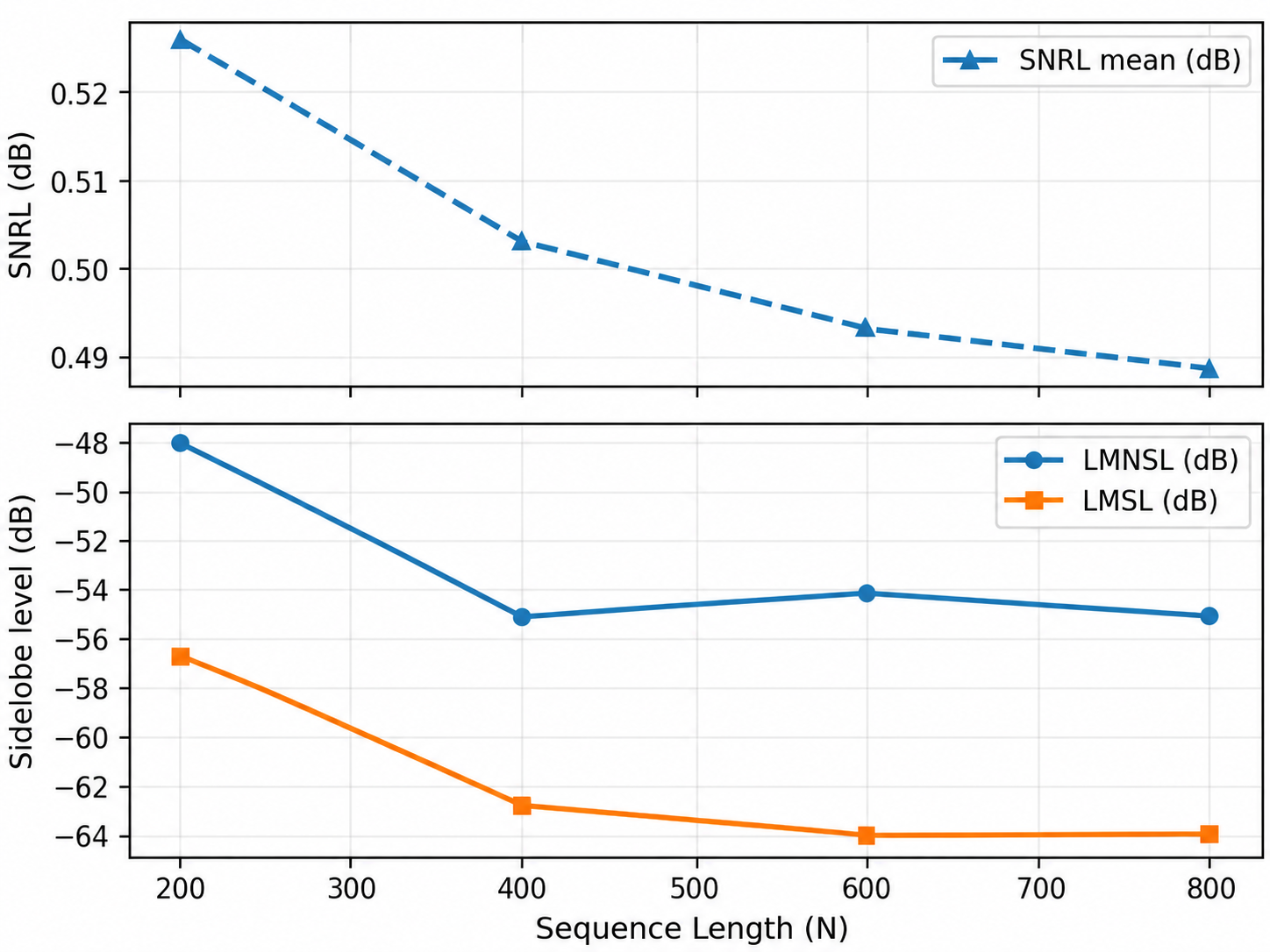}
        \label{fig:param_N}
    }
    \hfill
    \subfloat[]{
        \includegraphics[width=0.23\linewidth]{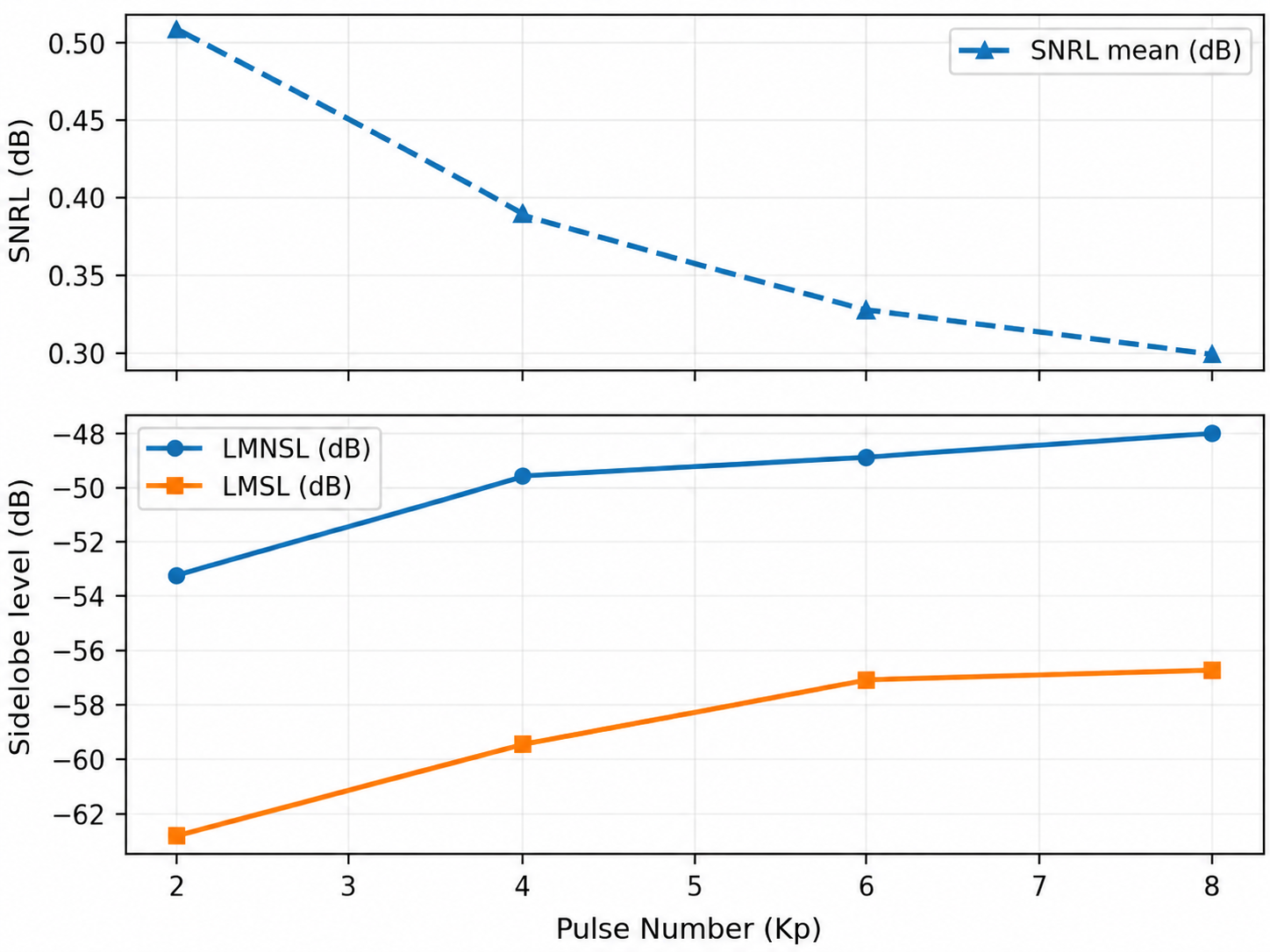}
        \label{fig:param_Kp}
    }
    \hfill
    \subfloat[]{
        \includegraphics[width=0.23\linewidth]{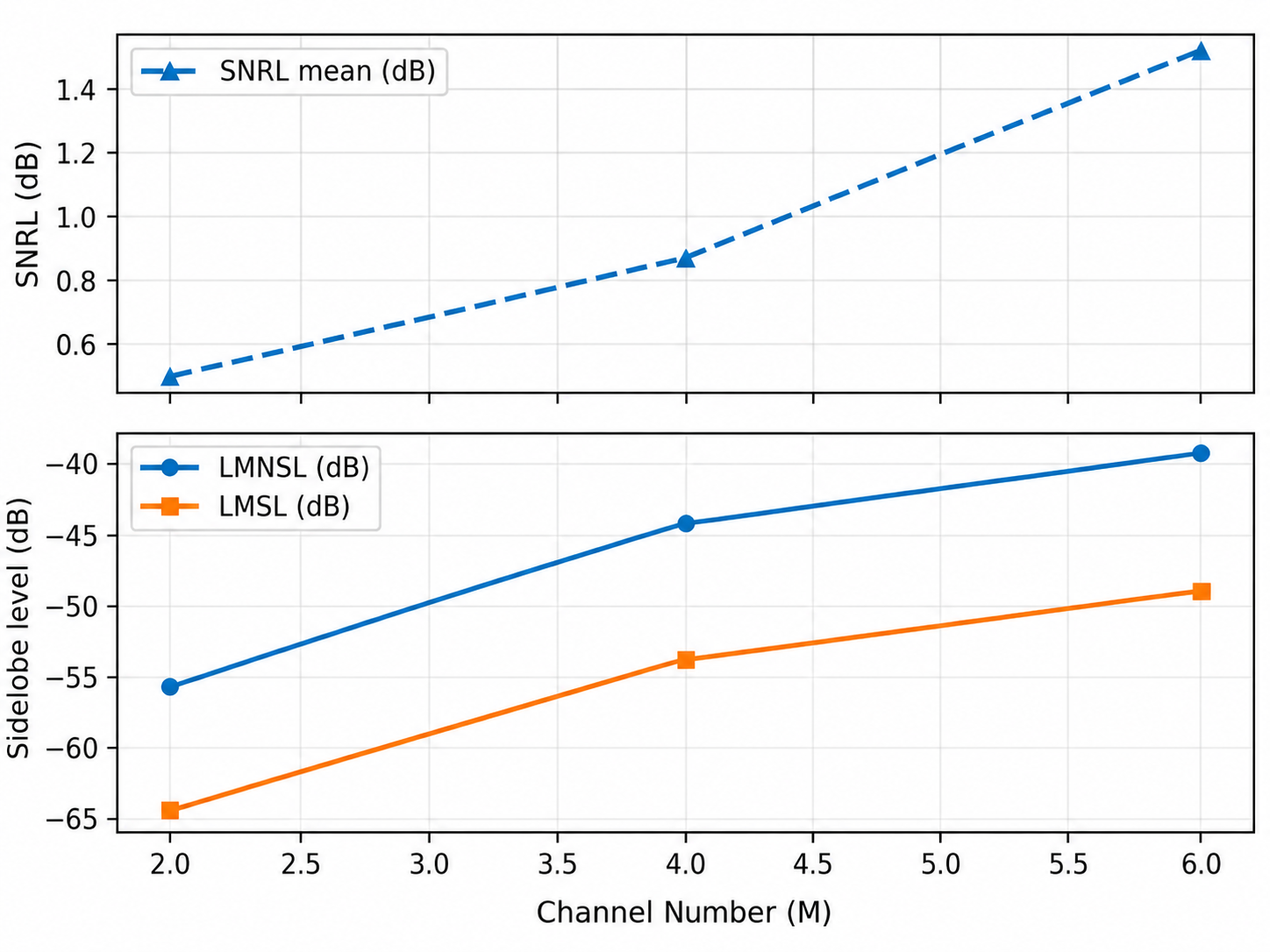}
        \label{fig:param_M}
    }
  \hfill
    \subfloat[]{
        \includegraphics[width=0.23\linewidth]{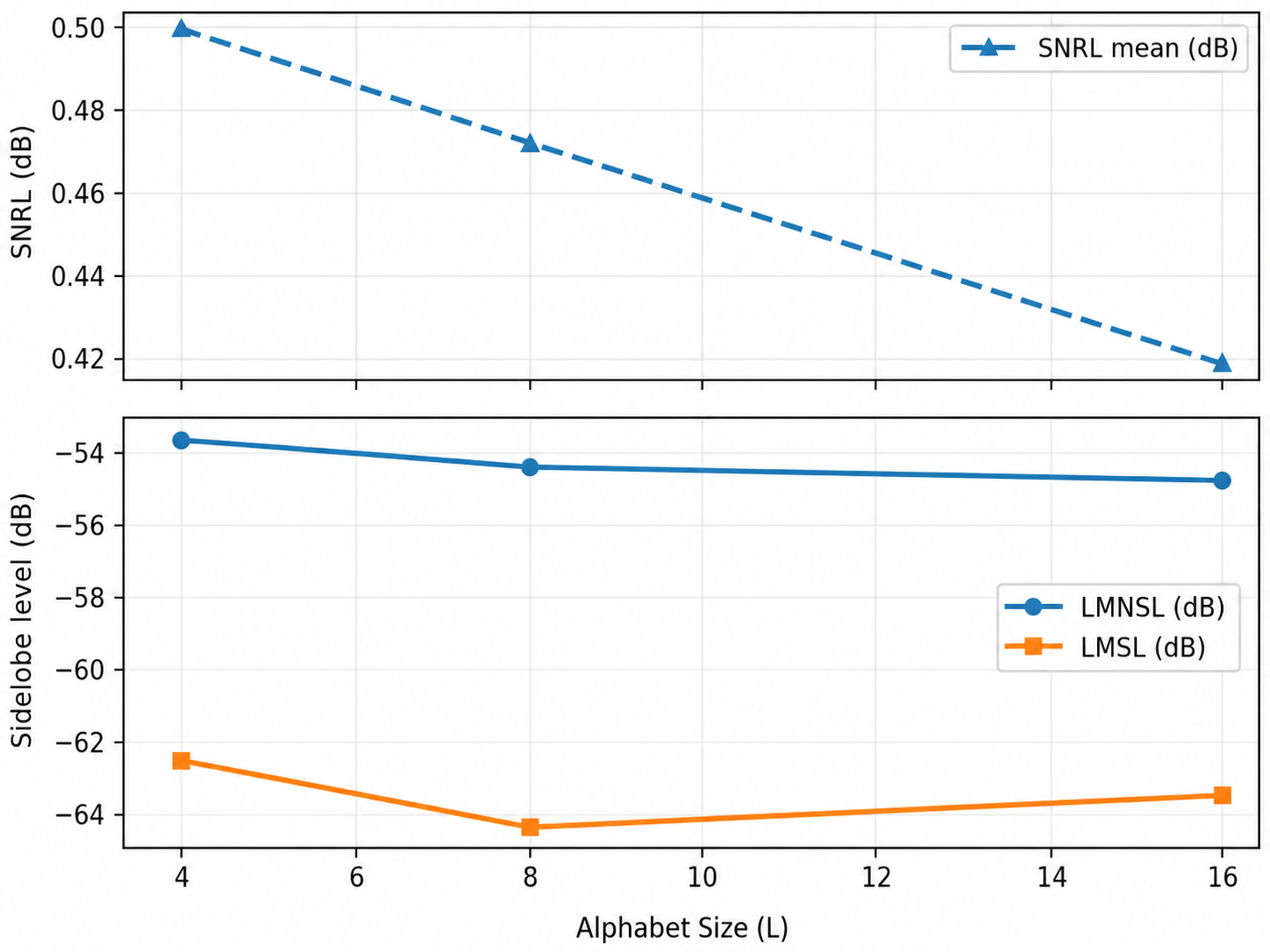}
        \label{fig:param_L}
    }

    \caption{Effects of system parameters on WISL suppression performance with $M=2$, $N=600$, $K_p=2$, $L_\phi=4$, and a nominal SNRL of $\mu=0.5$ dB unless otherwise stated. Nonzero-delay ROI samples have unit weight, and zero-delay cross-channel samples have weight $\eta_{\mathrm c}=100$. (a) Performance with different sequence lengths $N$; (b) performance with different numbers of subpulses $K_p$; (c) performance with different numbers of transmit channels $M$; (d) performance with different discrete-phase alphabet sizes $L_\phi$.}
    \label{fig:all_parameters_horizontal}
\end{figure*}

\textbf{Experimental Setup:}
Unless otherwise stated, the experiments use $M=2$, $N=600$, $K_p=2$, $L_\phi=4$, $Q=11$, $\|\boldsymbol{v}_m\|_2^2=N_u=NK_p=1200$, and a nominal SNRL of $\mu=0.5$ dB. The normalized Doppler interval is $[-0.5,0.5]$, and the delay ROI is $[-25,25]$. A specific parameter is changed only when discussing its effect; all other parameters remain unchanged.

\textbf{Different $N$:}
Given $M=2$, $K_p=2$, and $L_\phi=4$, $N$ is selected from $\{200, 400, 600, 800\}$.
The delay ROI is scaled proportionally with $N$, maintaining a constant ratio of ROI half-width to sequence length of $1/24$. Specifically, the delay ROI is set to $[-8, 8]$ for $N=200$, $[-17, 17]$ for $N=400$, $[-25, 25]$ for $N=600$, and $[-33, 33]$ for $N=800$. This proportional scaling ensures that the relative delay extent under evaluation remains consistent across different sequence lengths, following the convention in~\cite{Chen2024DPSW}.
As shown in Fig.~\ref{fig:param_N}, increasing $N$ consistently improves sidelobe suppression. The LMSL decreases from $-56$~dB at $N=200$ to $-63$~dB at $N=400$. The SNRL decreases slightly from $0.53$~dB to $0.49$~dB with increasing $N$. This improvement occurs because a longer CCS provides more discrete-phase degrees of freedom, enabling the waveforms across different subpulses to achieve better complementarity within the Doppler interval and consequently lower sidelobe levels of the ambiguity functions. As $N$ increases to $600$, the LMSL saturates at approximately $-64$~dB with no further decline, indicating that the sidelobe suppression gain from increased sequence length diminishes beyond this point under the $L_\phi=4$ constraint. Further LMSL reduction therefore requires a larger discrete-phase alphabet size, as illustrated in Fig.~\ref{fig:param_L}.

Different $K_p$
Given $M=2$, $N=600$, and $L=4$, $K_p$ is selected from $\{2, 4, 6, 8\}$
with unchanged ROI. As shown in Fig.~\ref{fig:param_Kp} , increasing $K_p$ degrades sidelobe suppression. The LMSL increases from $-63$dB when $K_p=2$ to $-57$dB when $K_p=8$. The SNRL decreases slightly from $0.5$ dB to $0.3$ dB with increasing $K_p$.  As $K_p$ increases, both LMSL and LMNSL degrade. This phenomenon differs  from the continuous-phase CCS waveform design \cite{Li2025CCS}, where  the phase sequences can take arbitrary values through iterative optimization.  However, for DPCSWs, with the limited  alphabet size, the  update of CD  algorithm can only select from a limited set of fixed phase values in each iteration, so each  additional subpulse adds quantization error that cannot be compensated by subsequent update process. Therefore,   these DPCSWs  can be transmitted periodically when in use. Besides, for applications requiring larger $K_p$, a finer alphabet or larger $L$ is necessary to maintain suppression performance, as confirmed in Section~\ref{subsec:param_study}.4.

\subsubsection{Different $M$}
Given $K_p=2$, $N=600$, and $L=4$, the  $M $ is selected from$\{2,4,6,8\}$.  As shown in Fig.~\ref{fig:param_M}, increasing $M$ consistently degrades sidelobe suppression while slightly reducing SNRL. As $M$ increases from 2 to 6, the LMNSL rises from $-56$\,dB to $-39$\,dB and the LMSL rises from $-65$\,dB to $-49$\,dB, representing a degradation of approximately 17\,dB and 16\,dB, respectively. The SNRL decreases from $0.5$\,dB to $1.5$\,dB over the same range.
The degradation in sidelobe suppression with increasing $M$ can be attributed to two factors. First, as M increases, the number of CAF combinations among different channels grows exponentially.
For example,  when M increase from 1 to 6, the number of CAF combinations increases from 1 to 30. In this case,  it is necessary to simultaneously suppress the sidelobe levels of 6 AAFs and 30 CAFs, , making the objective function highly difficult to optimize.
Furthermore, to solve the highly challenging objective function, the discrete phase sequences can only be selected from a finite discrete-phase alphabet, which constrains the sidelobe suppression performance.
  Therefore, as more channels are added, achieving simultaneous sidelobe suppression across
  all cross-channel becomes increasingly intractable within the limited set of discrete phase values.

\subsubsection{Different $L$}
Given $M=2$, $K_p=2$, and $N=600$, $L$ is selected from $\{2,4,6,8,10\}$. As shown in Fig.~\ref{fig:param_L}, both LMSL and LMNSL generally decrease as $L$ increases. The LMSL decreases from $-65.51$ dB when $L=2$ to $-68.72$ dB when $L=10$, while the LMNSL decreases from $-56.11$ dB to $-60.23$ dB. The SNRL decreases from $0.584$ dB when $L=2$ to $0.517$ dB when $L=8$, and then changes slightly to $0.523$ dB when $L=10$. The largest improvement occurs from $L=4$ to $L=6$, whereas increasing $L$ beyond $6$ brings comparatively limited further gain.

A larger alphabet reduces the per-entry quantization error, allowing the discrete-phase solution to more closely approximate the continuous-phase optimum. The pronounced gain from $L=4$ to $L=6$ reflects the fact that a finer discrete-phase alphabet provides more candidate phase values for the CD update, substantially reducing the residual sidelobe floor. As $L$ further increases to $8$ and $10$, the quantization error is no longer the only dominant bottleneck. Multichannel coupling and the finite ROI weighting become the primary limiting factors.

\subsubsection{Effect of different ROI and SNRL}

\begin{figure}[!ht]
    \centering
    \includegraphics[width=0.92\linewidth]{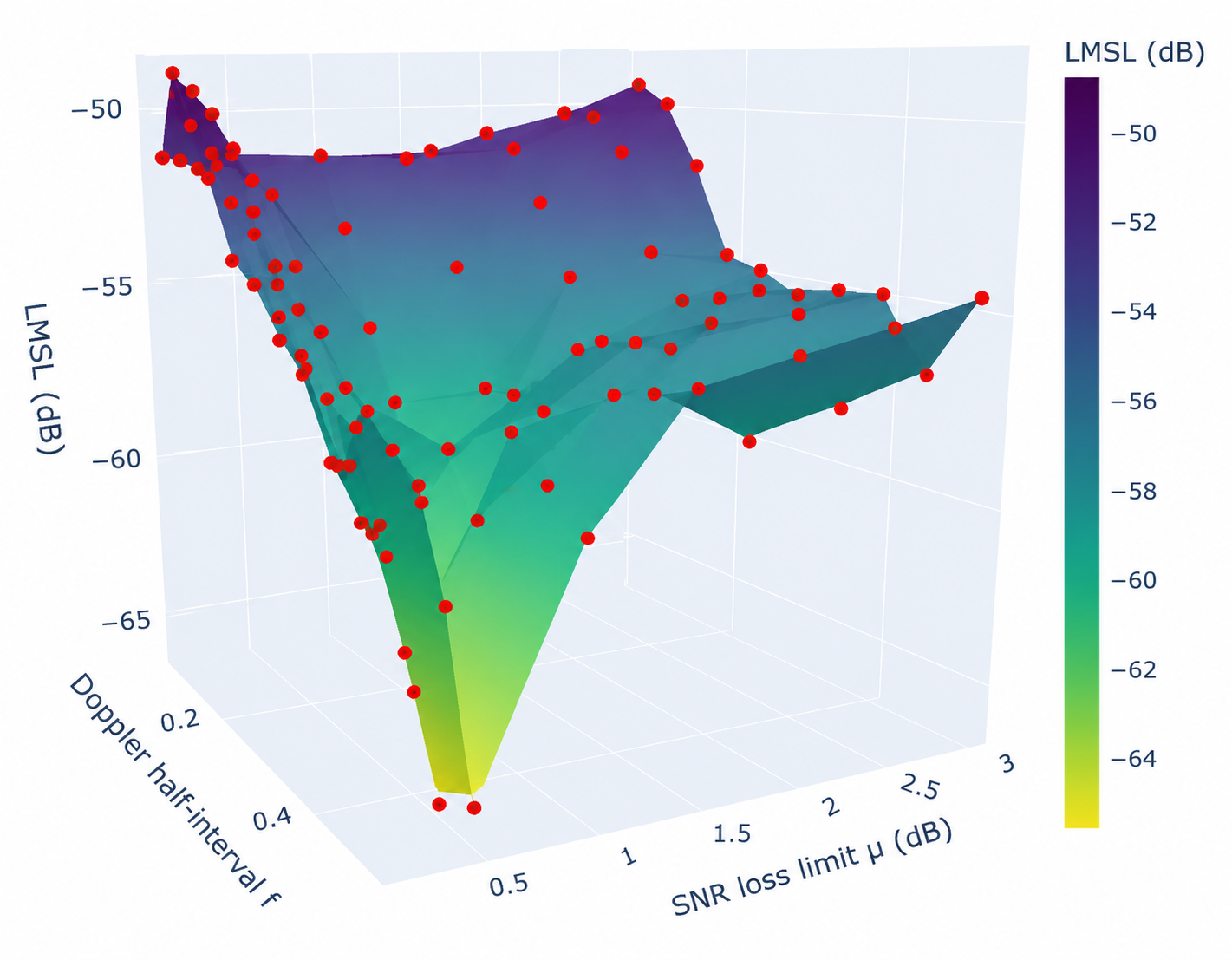}
    \caption{LMSL performance surface with different values of $f_{\max}$ and the nominal SNRL
             $\mu$. The surface is obtained by linear interpolation
             of 100 design points covering
             $f_{\max} \in \{0.05, 0.10, \ldots, 0.50\}$ and
             $\mu \in \{0.5, 1.0, \ldots, 3.0\}$~dB.
             Red dots represent the measured values.}
    \label{fig:perf_surface}
\end{figure}

Let $f_{\max}$ denote the normalized Doppler half-interval width, i.e., the
Doppler ROI is $[-f_{\max}, f_{\max}]$, where the
normalized Doppler frequency is $f=f_D T_r$.
Doppler half-interval $f_{max}$ is selected from
$\{0.05, 0.10, \ldots, 0.50\}$ and the nominal SNRL$\mu$ is selected from
$\{0.5, 1.0, 1.5, 2.0, 2.5, 3.0\}$~dB, with system parameters
fixed at $M = 2$, $K_p = 2$, $N = 600$, and $L = 4$.
The resulting performance surface is shown in
Fig.~\ref{fig:perf_surface}, and representative LMSL values are
listed in Table~\ref{tab:lmsl_sweep}.

As shown in Table~\ref{tab:lmsl_sweep}, when $\mu = 0.2$~dB, the LMSL decreases from $-55.0$~dB at $f_{\max} = 0.2$ to $-63.2$~dB at $f_{\max} = 0.45$. Similarly, when $\mu = 0.5$~dB, the LMSL drops from $-55.8$~dB at $f_{\max} = 0.2$ to $-66.3$~dB at $f_{\max} = 0.45$. Overall, the Doppler interval of $[-0.45, 0.45]$ achieves the lowest LMSL across all tested $\mu$ settings.

For a fixed $f_{\max}$, LMSL first improves as $\mu$ decreases from 3.0~dB
to 0.5~dB, then degrades below 0.5~dB, revealing an optimal level
$\mu^{*} = 0.5$~dB. This non-monotonic behavior arises from the joint
optimization structure. %
When $\mu$ is small, the mainlobe response is closer to the
matched-filter level. The penalty then places more emphasis on mainlobe
matching, leaving less flexibility for sidelobe suppression. An
excessively small $\mu$ can therefore degrade the trade-off. The value
$\mu^{*} = 0.5$~dB provides the best observed balance in this experiment.

The best LMSL of $-66.3$~dB is achieved at $f_{\max} = 0.45$ and
$\mu = 0.5$~dB, and Table~\ref{tab:lmsl_sweep} provides a direct
design guideline for selecting $f_{\max}$ and $\mu$ under given system
requirements.

\begin{table*}[!t]
  \renewcommand{\arraystretch}{1.25}
  \caption{LMSL~(dB) of the proposed scheme with different values of $f_{\max}$ and nominal SNRL $\mu$
  with $M=2$, $K_p=2$, $N=600$, $L=4$
  }
  \label{tab:lmsl_sweep}
  \centering
  \begin{tabular}{ccccccccccc}
  \toprule
  \diagbox{$[-f_{\max},f_{\max}]$}{$\mu$ (dB)}
      & 0.1 & 0.2 & 0.3 & 0.4 & 0.5
      & 1.0 & 1.5 & 2.0 & 2.5 & 3.0 \\
  \midrule
  $[-0.05,0.05]$ & $-51.3$ & $-51.4$ & $-51.8$ & $-51.3$ & $-51.3$ & $-51.4$ & $-51.6$ & $-50.8$ & $-50.2$ & $-49.1$ \\
  $[-0.10,0.10]$ & $-48.5$ & $-49.1$ & $-49.9$ & $-51.0$ & $-52.0$ & $-53.6$ & $-51.3$ & $-51.3$ & $-50.2$ & $-49.8$ \\
  $[-0.15,0.15]$ & $-50.2$ & $-51.0$ & $-51.1$ & $-52.8$ & $-52.3$ & $-56.5$ & $-54.8$ & $-52.9$ & $-51.3$ & $-51.9$ \\
  $[-0.20,0.20]$ & $-51.6$ & $-52.3$ & $-53.2$ & $-54.1$ & $-54.2$ & $-58.4$ & $-58.3$ & $-55.1$ & $-54.5$ & $-54.7$ \\
  $[-0.25,0.25]$ & $-53.6$ & $-55.0$ & $-54.3$ & $-55.0$ & $-55.8$ & $\mathbf{-61.0}$ & $-58.1$ & $-56.8$ & $-55.8$ & $-55.0$ \\
  $[-0.30,0.30]$ & $-53.9$ & $-54.9$ & $-55.9$ & $-55.4$ & $-56.9$ & $-59.0$ & $-58.2$ & $-56.5$ & $-55.4$ & $-55.6$ \\
  $[-0.35,0.35]$ & $-55.1$ & $-56.0$ & $-56.7$ & $-58.5$ & $\mathbf{-60.5}$ & $\mathbf{-60.5}$ & $-56.1$ & $-56.3$ & $-54.9$ & $-55.1$ \\
  $[-0.40,0.40]$ & $-55.4$ & $-59.6$ & $-57.0$ & $-57.8$ & $\mathbf{-63.1}$ & $-57.6$ & $-57.0$ & $-55.3$ & $-55.4$ & $-55.0$ \\
  $[-0.45,0.45]$ & $-57.3$ & $\mathbf{-63.2}$ & $-59.7$ & $\mathbf{-63.2}$ & $\mathbf{-66.3}$ & $-58.5$ & $-56.6$ & $-58.1$ & $-57.6$ &
  $-57.0$ \\
  $[-0.50,0.50]$ & $-55.7$ & $-56.6$ & $-57.4$ & $\mathbf{-60.4}$ & $\mathbf{-65.5}$ & $-59.3$ & $-56.1$ & $-55.6$ & $-55.1$ & $-54.6$ \\
  \bottomrule
  \end{tabular}
  \end{table*}

\subsection{Performance Comparisons between the Proposed Method and the SOTA Methods}
\label{subsec:comparison}
The proposed DPCSWs are compared against a state-of-the-art benchmark, i.e., the DPSSW generated by MMCD algorithm in \cite{Chen2024DPSW} and the SQNGD in \cite{Ma2026SQNGD} for joint sequence and filter design. For a fair comparison, the settings parameters are comparable for both methods, as shown in Table \ref{tab:sim_params}. The proposed DPCSWs  use a multi-pulse complementary structure with $K_p = 2$ and a shorter constituent sequence of $N = 600$, whereas DPSSW uses a single continuous sequence of length $N = 1200$. The delay ROI of DPSSW is set to $[-50, 50]$, and the delay ROI of DPCSWs reduces proportionally to $[-25, 25]$. Both algorithms are evaluated over the same normalized Doppler interval.

The WISL-MMCD baseline is implemented using the original fast-time Doppler model in~\cite{Chen2024DPSW}, whereas the proposed method uses the inter-pulse slow-time Doppler model associated with the CCS structure. For both methods, the LMSL and LMNSL are computed using the same normalization rule, range-Doppler ROI, and sidelobe index set. Therefore, the comparison preserves the native AF model of each method, although the two Doppler models are not identical.

\begin{table}[htbp]
\centering
\caption{Parameter settings for DPCSWs and DPSSW with $f_{\max}=0.5$, $N=1200$ and $\mu=0.5$ dB}
\label{tab:sim_params}
\renewcommand{\arraystretch}{1.2}
\begin{tabular}{lcc}
\hline
\textbf{Parameter} & \textbf{DPCSWs} & \textbf{DPSSW}\\
\hline
Number of Transmit Channels $M$ & $2$  & $2$ \\
Sequence Length per Pulse $N$ & $600$  & $1200$ \\
Number of Subpulses $K_p$ & $2$  & $1$ \\
Total Effective Sequence Length & $1200$  & $1200$ \\
Discrete-Phase Alphabet Size $L_\phi$ & $4$  & $4$ \\
SNRL $\mu$& $0.5$ dB  & $0.5$ dB \\
Delay ROI& $[-25, 25]$  & $[-50, 50]$ \\
Normalized Doppler Interval & $[-0.5, 0.5]$  & $[-0.5, 0.5]$ \\
\hline
\end{tabular}

\vspace{4pt}
\raggedright

\end{table}

\begin{figure*}[!ht]
    \centering
    \subfloat[]{
        \includegraphics[width=0.23\linewidth]{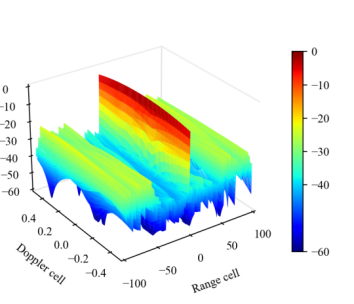}
        \label{fig:mmcd_hh}
    }
 \hfill
    \subfloat[]{
        \includegraphics[width=0.23\linewidth]{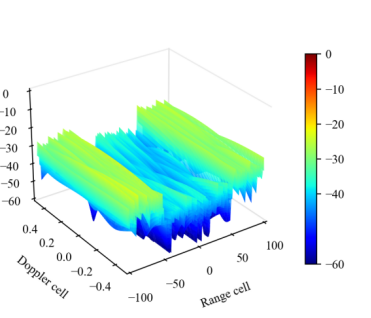}
        \label{fig:mmcd_hv}
    }
    \hfill
    \subfloat[]{
        \includegraphics[width=0.23\linewidth]{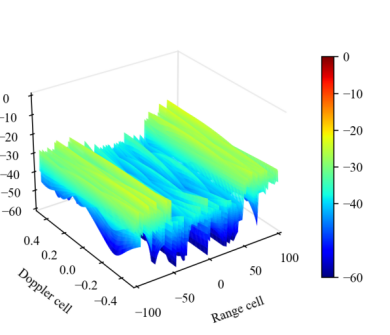}
        \label{fig:mmcd_vh}
    }
    \hfill
    \subfloat[]{
        \includegraphics[width=0.23\linewidth]{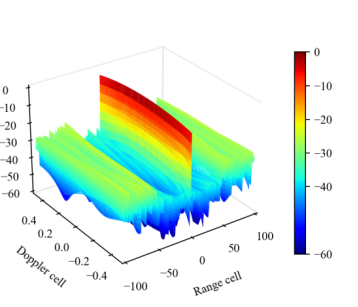}
        \label{fig:mmcd_vv}
    }
    \vspace{-0.2cm}
  \subfloat[]{
        \includegraphics[width=0.23\linewidth]{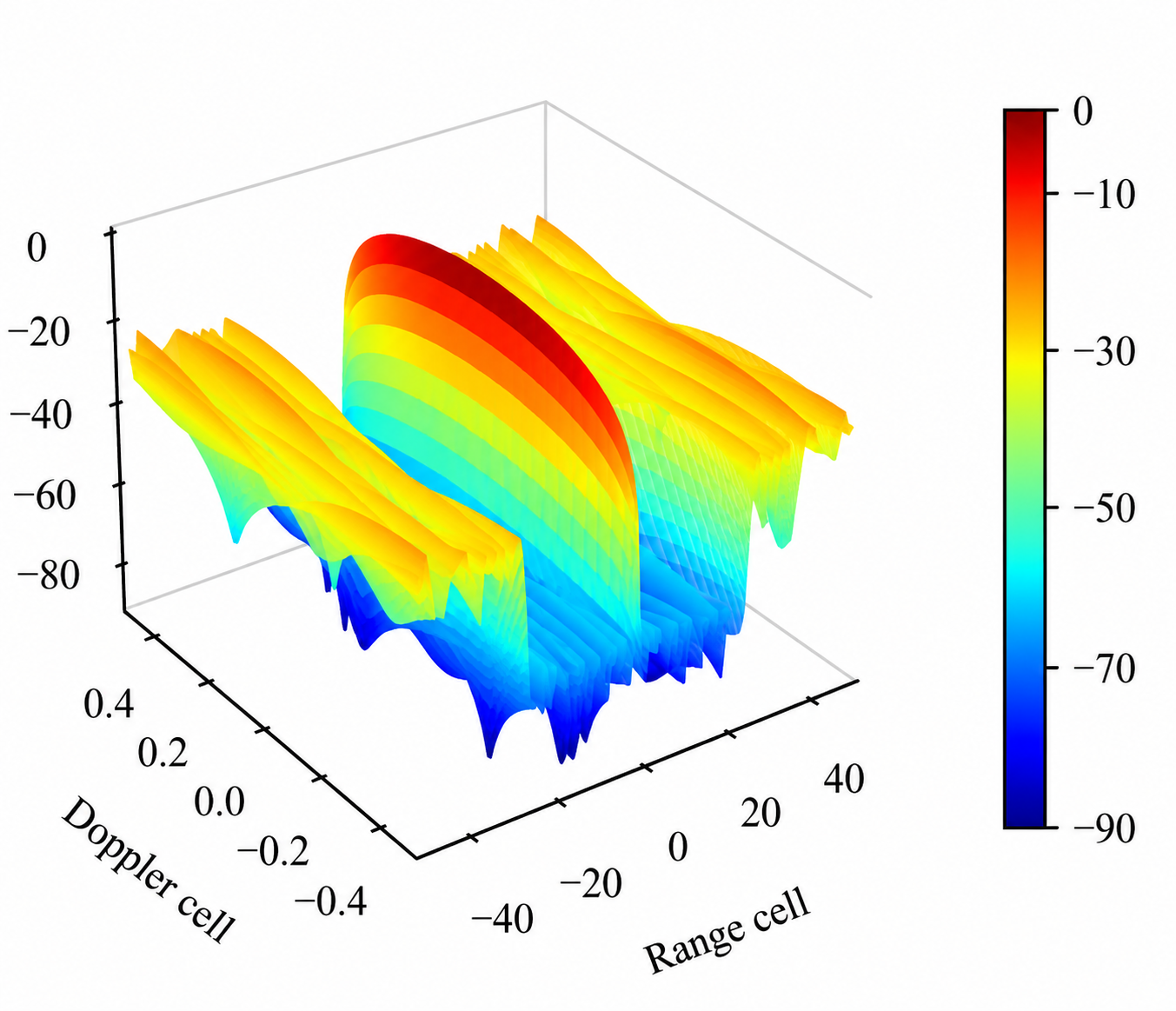}
        \label{fig:ccs_hh}
    }
    \hfill
    \subfloat[]{
        \includegraphics[width=0.23\linewidth]{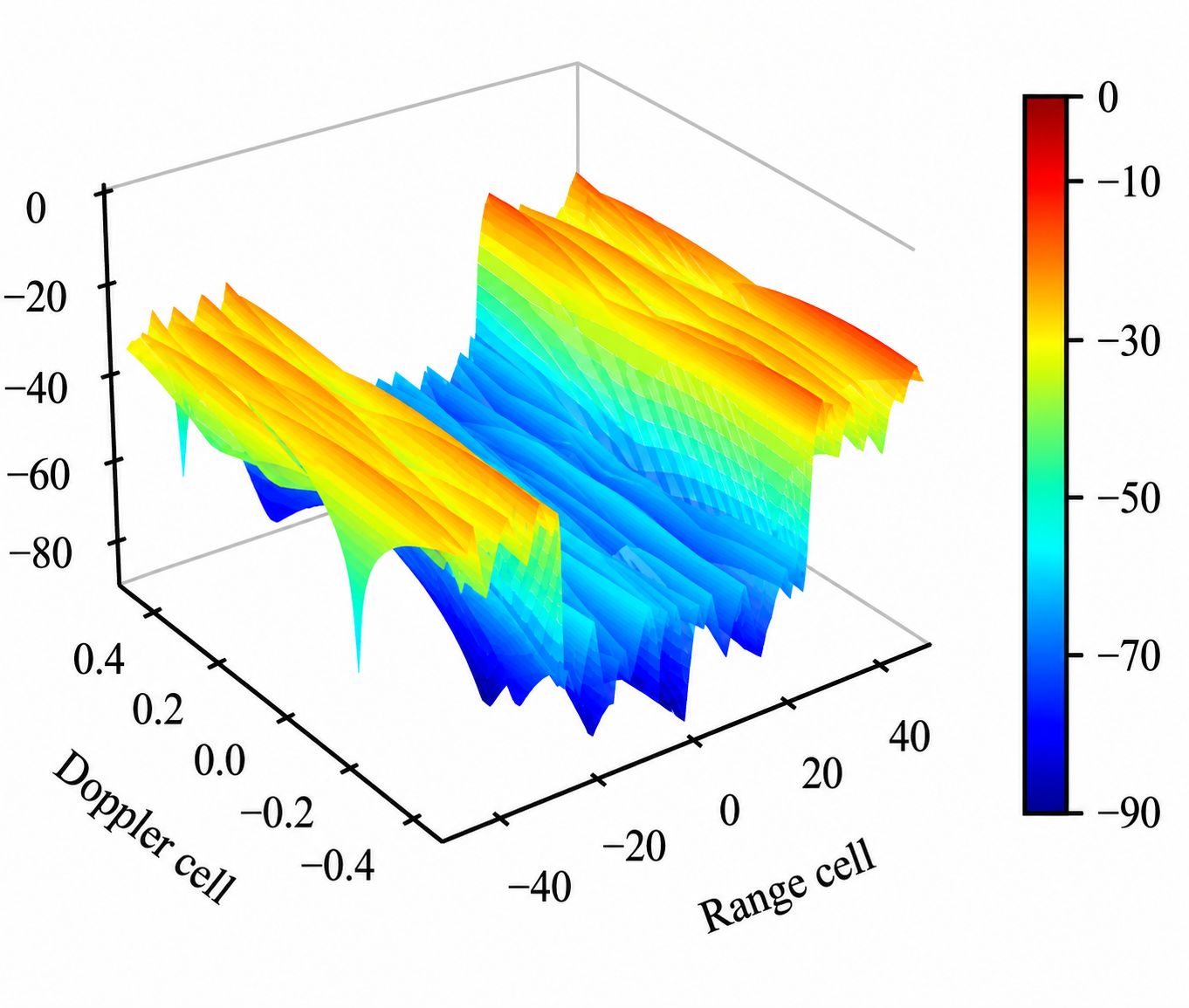}
        \label{fig:ccs_hv}
    }
    \hfill
    \subfloat[]{
        \includegraphics[width=0.23\linewidth]{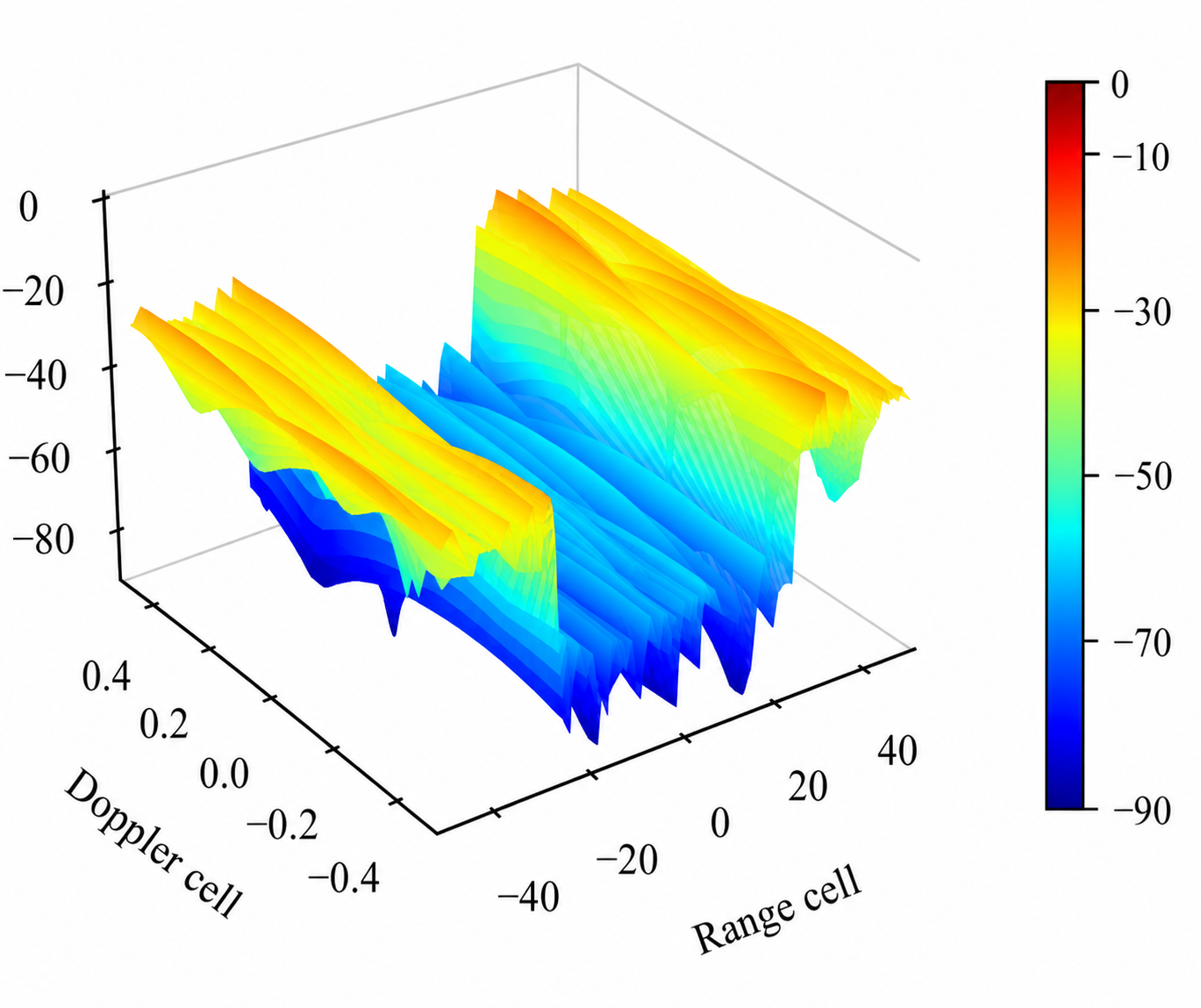}
        \label{fig:ccs_vh}
    }
    \hfill
    \subfloat[]{
        \includegraphics[width=0.23\linewidth]{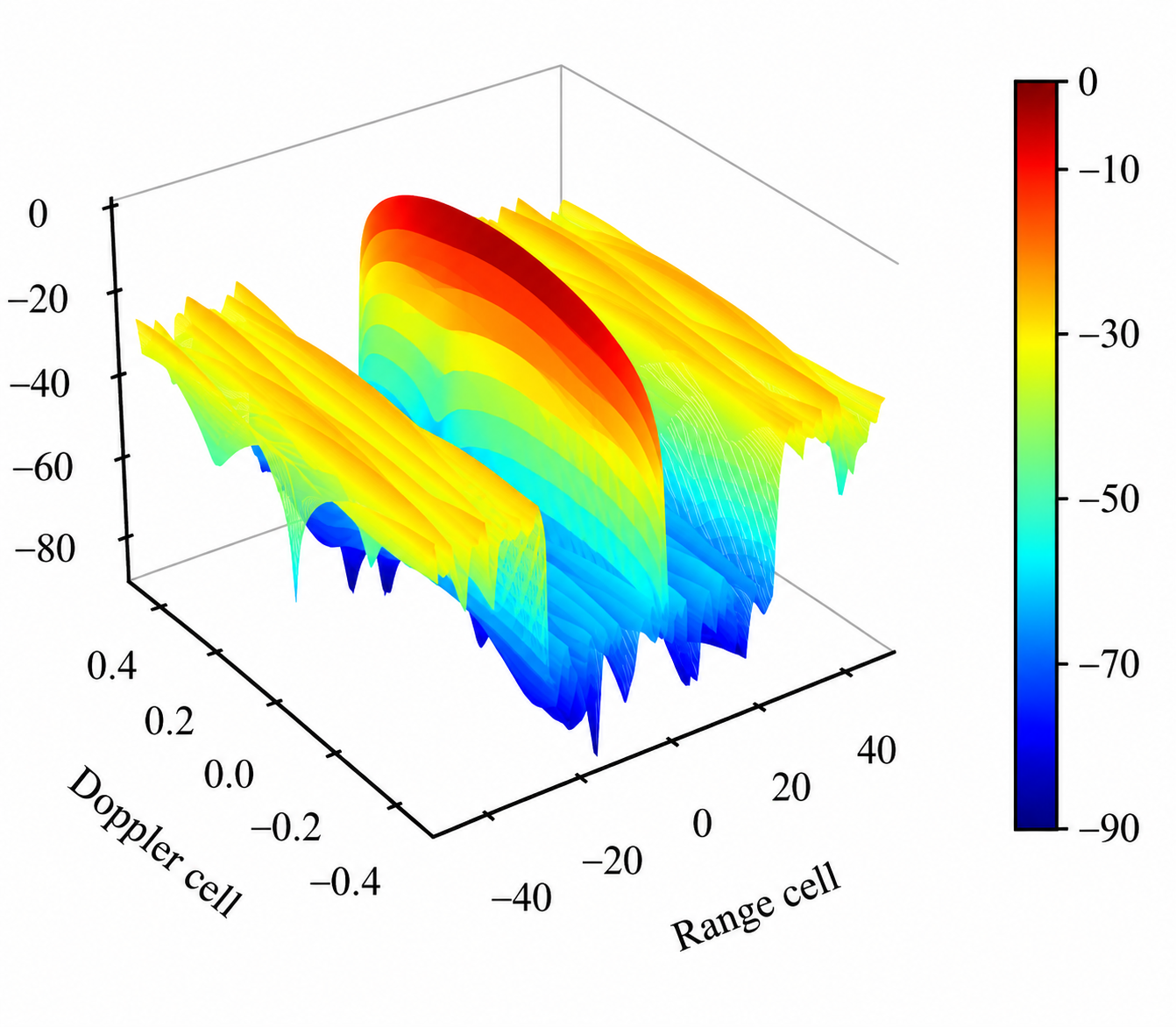}

  \label{fig:ccs_vv}
    }
    \caption{Comparisons of AAFs and CAFs between the DPSSW and proposed DPCSWs algorithms with $M=2$, $N=1200$, $f_{\max}=0.5$, $\mu=0.5$ dB, and delay ROIs $[-50,50]$ for DPSSW and $[-25,25]$ for DPCSWs. (a) AAF of $u_1$ and $v_1$ for DPSSW; (b)  CAF of $u_1$ and $v_2$ for DPSSW; (c) CAF of $u_2$ and $v_1$ for DPSSW; (d) AAF of $u_2$ and $v_2$ for DPSSW; (e) AAF of $u_1$ and $v_1$ for the proposed DPCSWs; (f)  CAF of $u_1$ and $v_2$ for the proposed  DPCSWs; (g) CAF of $u_2$ and $v_1$ for the proposed DPCSWs; (h) AAF of $u_2$ and $v_2$ for the proposed DPCSWs;}
    \label{fig:af_comparison}
\end{figure*}

The comparisons of AAFs and CAFs of proposed DPCSWs and DPSSW are shown in Fig. \ref{fig:af_comparison}. The AAFs and CAFs of DPSSW \cite{Chen2024DPSW} are shown in Fig. \ref{fig:af_comparison}(a)--(d), the AAFs and CAFs of the proposed DPCSWs are shown in Fig. \ref{fig:af_comparison}(e)--(h). For DPSSW, the auto-channel peak sidelobe level remains near $-35$\,dB, and the cross-channel sidelobe levels are suppressed to approximately $-30$\,dB. For the proposed DPCSWs, the auto-channel peak sidelobe levels are reduced to below $-55$\,dB, and the cross-channel sidelobe levels are simultaneously reduced to below $-55$\,dB, showing near-orthogonality between channels. This improvement stems from the multi-pulse complementary structure and the mismatched receive filter in the proposed framework.

Comparisons of the LMSL (dB) and LMNSL (dB) for DPSSW \cite{Chen2024DPSW}, SQNGD method \cite{Ma2026SQNGD}, and the proposed DPCSWs are shown in Table \ref{tab:comparison}. In Table  \ref{tab:comparison}, the proposed DPCSWs achieve a LMNSL of -55.94 dB and a LMSL of -64.36 dB, which outperforms DPSSW \cite{Chen2024DPSW} by approximately 20.8 dB in LMNSL and 16.6 dB in LMSL, and outperforms SQNGD \cite{Ma2026SQNGD} by  approximately 18.2 dB in LMNSL and 25.4 dB in LMSL while maintaining a nearly identical SNRL. These results confirm the superiorities of the complementary  structure of CCS as well as the joint transmitter-receiver design framework.

Under the above native-model evaluation settings, the proposed method achieves lower LMSL and LMNSL than WISL-MMCD. The observed performance difference reflects the combined effects of the waveform structure, Doppler model, and optimization method. It should not be interpreted as a pure algorithmic gain under an identical optimization problem.

\begin{table}[htbp]
\centering
\caption{ Comparisons of the LMSL (dB) and LMNSL (dB)  with $M=2$, $N=1200$, $f_{\max}=0.5$ and $\mu=0.5$ dB among different algorithms.}
\label{tab:comparison}
\renewcommand{\arraystretch}{1.2}
\begin{tabular}{lccc}
\hline
\textbf{Algorithm} & \textbf{LMNSL (dB)} & \textbf{LMSL (dB)} & \textbf{SNRL (dB)} \\
DPSSW \cite{Chen2024DPSW}& $-35.16$ & $-47.77$ & $0.508$ \\
 SQNGD \cite{Ma2026SQNGD}& -37.69& -38.93&0.500\\
\textbf{Proposed DPCSWs}& $\mathbf{-55.94}$ & $\mathbf{-64.36}$ & $\mathbf{0.498}$ \\
\hline
\end{tabular}

\vspace{4pt}
\raggedright
\end{table}

\subsubsection{Convergence Analysis}
\label{subsubsec:convergence}
\begin{figure}[!ht]
\centering
\includegraphics[width=0.98\columnwidth]{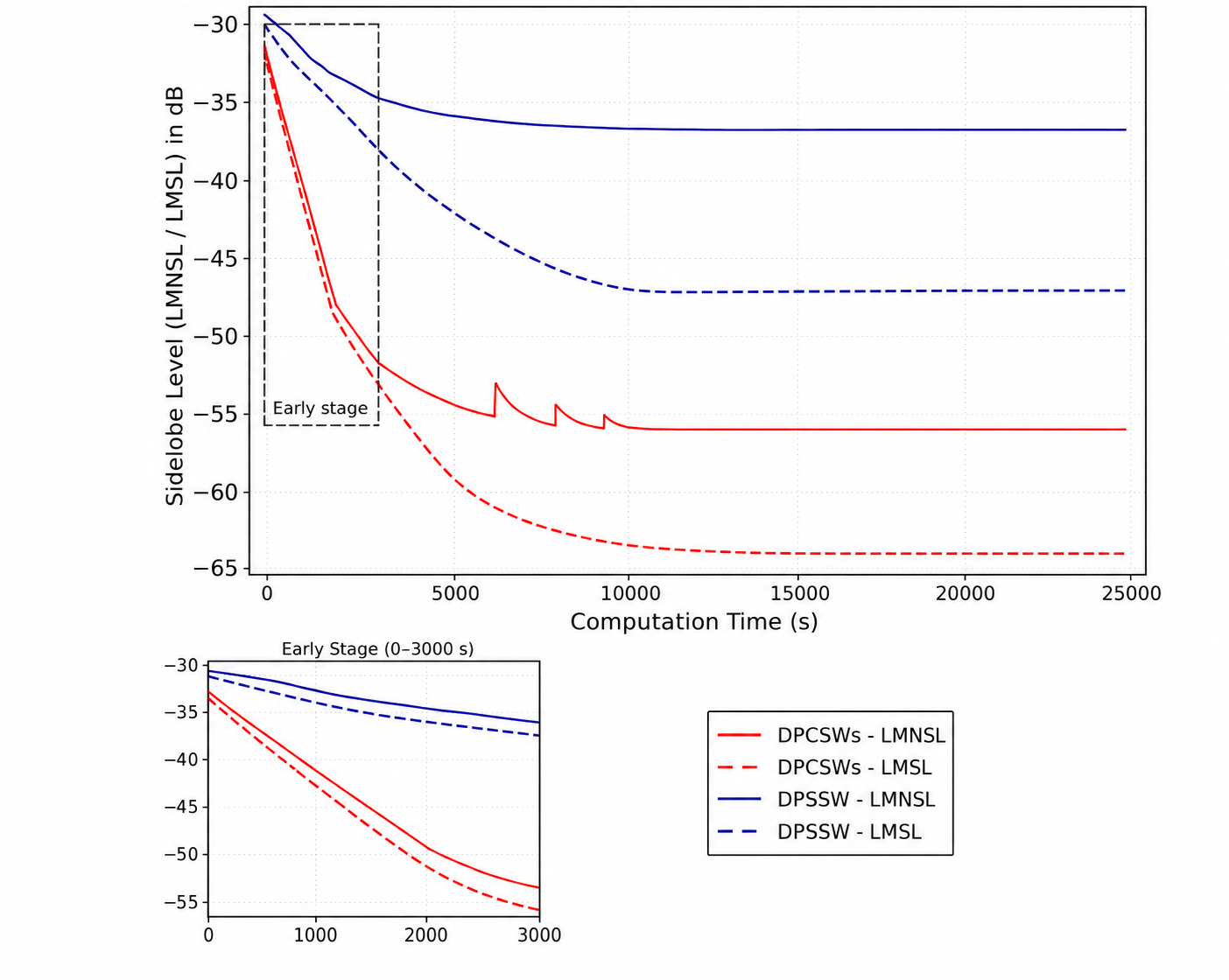}
\caption{Convergences analysis between DPSSW ~\cite{Chen2024DPSW} and DPCSWs with
$M=2$, $N=1200$,
$f_{\max}=0.5$, and $\mu=0.5$ dB.}
\label{fig:convergence_combined}
\end{figure}

Fig. \ref{fig:convergence_combined} compares the convergence of the proposed DPCSWs and DPSSW. The main panel shows the complete convergence trajectories, while the upper-right inset separately redraws the first $3{,}000$ s. During the early stage, the LMNSL of the proposed DPCSWs algorithm reduces rapidly from approximately $-31$ dB to below $-50$ dB, whereas the LMNSL of DPSSW reduces from approximately $-30$ dB to $-35$ dB. The curves then continue to decrease smoothly and reach a steady state. The DPSSW basically
converges at $11{,}000$ s, with $LMNSL=-35.16$ dB and $LMSL=-47.77$ dB, while the proposed DPCSWs continue declining and converge at $12{,}000$ s, with $LMNSL=-55.94$ dB and $LMSL=-64.36$ dB.\

The convergence time of DPCSWs is $24{,}867.65$ s and for DPSSW is $24{,}634.45$ s, with per-iteration costs of $134.3$ s and $162.5$ s, respectively. The convergence times of DPCSWs and DPSSW are close, but the proposed DPCSWs achieve approximately 20 dB lower LMNSL and 16 dB lower LMSL compared with DPSSW under their respective native AF evaluation models.
\subsection{Comparison Results between the Proposed DPCSWs and Transmit-Only Methods}
\label{subsec:sqao}
Note that when the receiver filter coefficients are set to all ones, the proposed DPCSWs degenerate to transmit-only method. Here the proposed scheme is compared   with the existing transmit-only discrete complementary sequence waveform schemes, such as WeBEST-e \cite{Raei2023WISL}, WPSL-CD \cite{Huang2020Doppler}, and a transmit-only soft-quantization alternating optimization (SQAO) scheme. For a fair comparison,  a transmitter-only design method based on the CD algorithm is also added, named as CD-only CCS scheme.
The comparison results conducted among these algorithms  are shown in  Table~\ref{tab:sqao}.
Table~\ref{tab:sqao} shows that SQAO scheme and CD-only CCS scheme achieve comparable sidelobe levels, with LMNSL values of $-31.59$\,dB and $-29.87$\,dB respectively.
The proposed DPCSWs with $\mu\approx0$\,dB achieves an LMNSL of $-46.46$\,dB and an LMSL of $-56.22$\,dB, improving over SQAO by $14.9$\,dB and $16.4$\,dB respectively,   over WeBEST-e by $11.3$ dB and $15.8$ dB
respectively and  over WPSL-CD by $18.2$ dB and $20.3$ dB, respectively, at a near-zero SNRL of $0.024$\,dB.

  \begin{table}[htbp]
  \centering
  \caption{Comparison among the proposed DPCSWs and other matched-filter algorithms.}
  \label{tab:sqao}
  \renewcommand{\arraystretch}{1.15}
  \footnotesize
  \begin{tabular}{lcc}
  \hline
  \textbf{Method} & \textbf{LMNSL} & \textbf{LMSL} \\
  & \textbf{(dB)} & \textbf{(dB)} \\
  \hline
  SQAO                    & $-31.59$ & $-39.79$ \\
 WeBEST-e \cite{Raei2023WISL}& -25.18& -40.48\\
 WPSL-CD \cite{Huang2020Doppler}& -28.26& -35.98\\
CD-only  CCS                & $-29.87$ & $-37.31$ \\
  \textbf{The proposed DPCSWs}       & $\mathbf{-46.46}$ & $\mathbf{-56.22}$ \\
  \hline
  \end{tabular}
  \end{table}

\section{CONCLUSIONS}
\label{sec:conclusion}
This paper proposed a joint transmitter-receiver optimization architecture to design Doppler-resilient DPCSW waveforms and receiving filters, aiming to achieve ideal AAFs of the co-channel and near-zero CAFs of corss-channels for multi-channel radar systems. A MOOP is formulated to achieve trade-offs among LMSL, LMNSL, and SNRL metrics. The problem is solved using an MM-CD alternating iterative optimization framework, together with an adaptive PTIRO to further suppress sidelobes within the ROI region. The effects of various system parameters and SNRL  constraints on performance are discussed, including sequence length, phase alphabet size, number of channels, number of subpulses, and Doppler intervals. Numerical results demonstrated the effectiveness of the proposed framework. The proposed DPCSWs achieve an LMNSL of $-55.94$\,dB and an LMSL of $-64.36$\,dB within the delay ROI $n\in[-25,25]$ and normalized Doppler interval $[-0.5,0.5]$, with an SNRL of $0.5$\,dB. Moreover, incorporating SQUAREM acceleration and FFT into the MM-CD framework reduces convergence time by over $42\%$.

\end{document}